\documentclass[9pt,letterpaper,journal]{IEEEtran}
\usepackage[letterpaper,left=0.65in,right=0.65in,top=0.7in,bottom=0.7in,columnsep=0.2in]{geometry}
\usepackage{amsmath,amssymb,amsfonts}
\usepackage{xcolor}
\usepackage{algorithmic}
\usepackage{graphicx}
\usepackage{array} %
\usepackage{booktabs}
\usepackage{multirow}
\usepackage{graphicx}
\usepackage{algorithm,algorithmic}
\usepackage{hyperref}
\usepackage{textcomp}
\usepackage[nocompress]{cite}
\usepackage{makecell}
\usepackage[switch,pagewise]{lineno}  %
\usepackage[utf8]{inputenc} %
\usepackage{CJKutf8}            %
\usepackage{booktabs,tabularx,array}
\usepackage{rotating}
\usepackage{pdflscape}
\usepackage{threeparttable}
\usepackage{tikz}
\usetikzlibrary{arrows.meta,positioning,fit,backgrounds,calc}

\hypersetup{
    hidelinks
}

\newcolumntype{Y}{>{\raggedright\arraybackslash}X}
\newcommand{\mv}[1]{\mbox{\boldmath{$ #1 $}}}
\newcounter{questionbox}

\begin{document}
\begin{CJK}{UTF8}{gbsn}         %
\bstctlcite{IEEEexample:BSTcontrol}
\title{Holographic Bio-Radar for Spatiotemporal Fine-Grained Physiological Sensing: A Survey}
\author{Wei~Ren, Yimeng~Zhao, Shuqin~Dong, Jiahao~Zheng,
Changzhan~Gu,~\IEEEmembership{Senior~Member,~IEEE}, \\
Quanhua~Liu,~\IEEEmembership{Senior~Member,~IEEE}, Jianqi~Wang, Dapeng~Wu,~\IEEEmembership{Fellow,~IEEE},
and Fugui~Qi%
  \thanks{Wei Ren and Jiahao Zheng are with the Department of Computer Science, City University of Hong Kong, Hong Kong, China (e-mail: \href{mailto:weiren_thu@163.com}{\fontencoding{T1}\selectfont weiren\_thu@163.com}).}%
  \thanks{Yimeng Zhao is with the School of Information and Communications Engineering, Xi'an Jiaotong University, Xi'an, Shaanxi 710049, China.}%
  \thanks{Shuqin Dong is with the Department of Electrical Engineering, City University of Hong Kong, Hong Kong, China.}%
  \thanks{Changzhan Gu is with the Department of Electronic Engineering, Shanghai Jiao Tong University, Shanghai 200240, China.}%
  \thanks{Quanhua Liu is with the School of Information and Electronics, Beijing Institute of Technology, Beijing 100081, China.}%
  \thanks{Jianqi Wang is with the School of Biomedical Engineering, Fourth Military Medical University, Xi'an 710032, China.}%
  \thanks{Dapeng Wu is with the Department of Computer Science, City University of Hong Kong, Hong Kong, China.}%
  \thanks{Fugui Qi is with the School of Biomedical Engineering and the Military Medical Innovation Center, Fourth Military Medical University, Xi'an 710032, China.}%
  \thanks{Corresponding author: Fugui Qi.}%
}

\markboth{Preprint}%
{Holographic Bio-Radar: A Survey}

\IEEEaftertitletext{%
  \vspace{-2\baselineskip}%
  {\centering\normalfont\small
  This work has been submitted to the IEEE for possible publication.\\
  Copyright may be transferred without notice, after which this version may no longer be accessible.\par}%
  \medskip}
\maketitle

\begin{abstract}
Radar offers a contactless way to monitor disease-related changes in cardiac and respiratory function through body-surface motion.
In this review, Holographic Bio-Radar denotes radar sensing that resolves motion at distinct anatomical sites and preserves local waveform shape and timing within each cardiac or respiratory cycle.
The field lacks a unified theoretical framework for comparing sensing methods and interpreting the motion they measure.
We link the electromagnetic inverse problem of recovering site-specific motion from radar echoes to the physiological inverse problem of inferring the events that generated that motion.
We draw on cardiopulmonary mechanics to explain why distributed thoracic motions vary by site and on electromagnetic scattering theory to describe how these motions modulate radar measurements.
Using this framework, we compare signal processing methods and hardware systems in terms of spatial discrimination and temporal waveform fidelity.
We also assess how synchronized reference measurements in available datasets support physiological interpretation.
Across applications, research priorities include clarifying physiological origins of waveform features, recovering site-specific waveforms reliably, collecting data across diverse settings, and standardizing clinical validation.
This synthesis provides a common basis for comparing studies and guides radar system design for disease screening and long-term monitoring.
\end{abstract}


\section{Introduction}
\label{sec:introduction}

\subsection{Background, Motivation, Problem, and Challenges}
\label{sec:intro_background}

Continuous and accurate physiological monitoring is of great importance for healthcare, rehabilitation, sleep monitoring, elderly care, and human--computer interaction~\cite{Majumder2017WearableSensors,Heikenfeld2018WearableSensors}.
Conventional contact-based sensors, such as electrodes for recording an electrocardiogram (ECG), photoplethysmography (PPG) sensors, and respiratory belts, can provide reliable physiological measurements under controlled conditions.
However, their dependence on direct skin contact, proper attachment, and long-term user compliance limits their applicability in many practical scenarios, especially for infants, elderly individuals, burn patients, and subjects requiring long-term unobtrusive monitoring~\cite{Majumder2017WearableSensors,Heikenfeld2018WearableSensors}.
Wearable near-field radio-frequency sensors can measure breathing and cardiac activity through clothing~\cite{hui2018nearfield,sharma2020wearablerf}.

\begin{figure*}[!t]
    \centering
    \includegraphics[width=\textwidth]{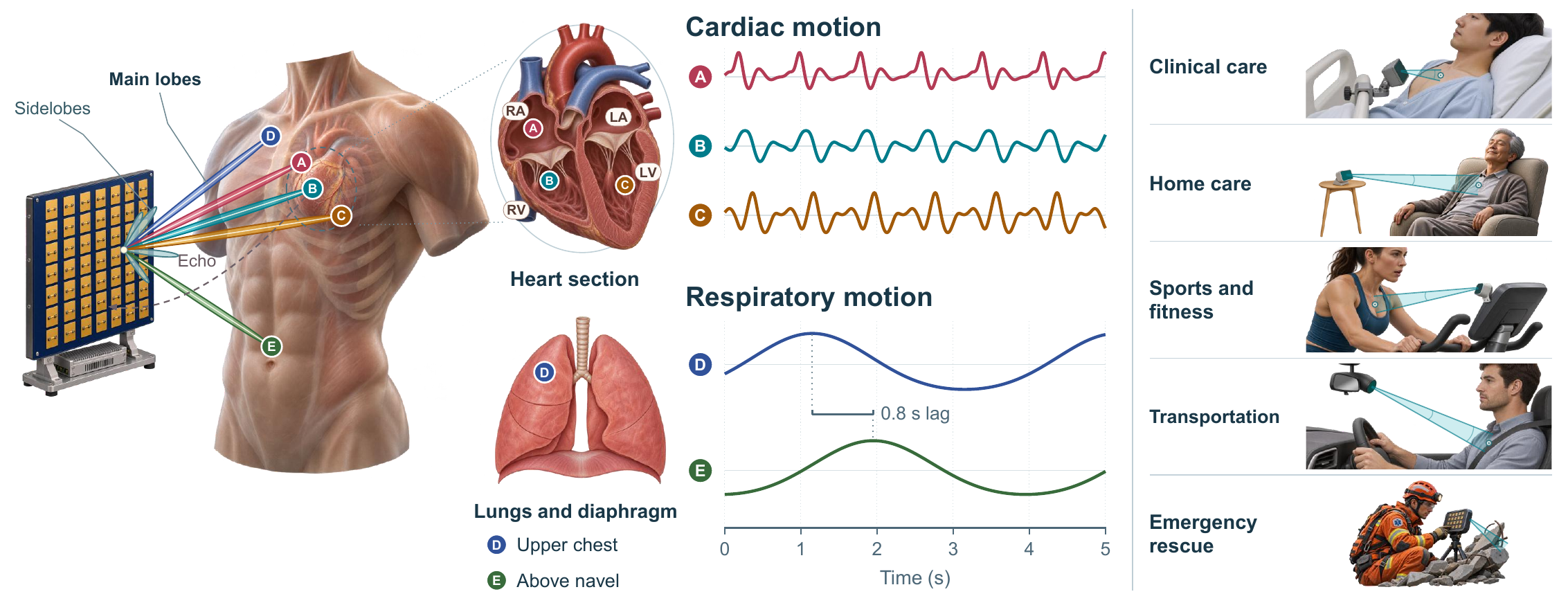}
    \par
    \caption{Holographic Bio-Radar: sensing principle and potential applications. The radar combines high spatial resolution with fine-grained spatiotemporal processing, allowing it to estimate distributed thoracic motion from site-specific echoes and, in turn, infer cardiopulmonary activity from the recovered waveforms. The physiological basis for this approach is that cardiac contraction and breathing produce motion patterns that vary across the thoracic surface. Potential applications include clinical care, home care, sports and fitness, transportation, and emergency rescue.}
    \label{fig:holographic_bio_radar}
\end{figure*}

Radar-based physiological sensing, also referred to as bio-radar sensing, provides a promising contactless alternative by detecting subtle mechanical motions induced by respiration, heartbeat, and other cardiopulmonary activities~\cite{Wang2007NewMethod,Lu2009ContactFree,zhang2019bioradar,Li2013ReviewDopplerRadar,BoricLubecke2016DopplerRadar}.
By transmitting electromagnetic waves toward the human body and analyzing the reflected signals, radar systems can capture these weak mechanical motions and infer the physiological status of subjects without physical contact~\cite{mercuri2019vitalsign,li2019onthego}.
Benefiting from advances in radar hardware, such as millimeter-wave (mmWave) radar and multiple-input multiple-output (MIMO) radar, together with high-resolution spatiotemporal signal processing and data-driven approaches, bio-radar sensing has evolved from simple vital-sign rate estimation toward more detailed physiological information extraction~\cite{Wu2023MmWaveReview,Cardillo2020MIMOReview,zhang2024longtermcardiac,lu2026contactless12lead}.

Early studies on bio-radar sensing mainly focused on estimating vital signs, such as respiration rate (RR) and heart rate (HR)~\cite{Li2013ReviewDopplerRadar,BoricLubecke2016DopplerRadar}.
From the spatial perspective, these studies often treated the entire torso as a single observation region.
From the temporal perspective, they mainly characterized the dominant rhythmic components (e.g., RR and HR) of physiological activities.
Although these vital signs are clinically useful, they provide only limited information about the underlying physiological status.
In reality, human thoracic motion is spatially heterogeneous: different thoracic regions may exhibit different vibration amplitudes, phases, and frequency components due to anatomical structures and cardiopulmonary mechanics~\cite{Cala1996ChestWall,Aliverti2001Compartmental}.
Meanwhile, physiological activities are temporally structured, since a complete cardiac or respiratory cycle contains multiple mechanical events rather than only a dominant frequency component~\cite{Zhang2022FineHeartbeat,xu2021cardiacwave}.
Therefore, future bio-radar sensing is expected to further explore where physiological motions occur, how different thoracic regions contribute to these motions, and how fine temporal waveforms reflect physiological status.

This motivates the study of \emph{Holographic Bio-Radar}.
Holographic Bio-Radar is a radar sensing technique that exploits high spatial resolution to estimate distributed thoracic motion from site-specific echoes~\cite{Cardillo2020MIMOReview,ren2024noncontact,zhu2026multidimensional}, thereby enabling inference of the underlying physiological activity from the recovered motion waveforms.
Here, ``holographic'' refers to the ability to resolve both where thoracic motion occurs and how the local waveform evolves within each cardiac or respiratory cycle.
This distinction has a physiological basis: respiratory motion varies across thoracoabdominal regions~\cite{Aliverti2001Compartmental}, and cardiac mechanical activity exhibits regional differences in ventricular wave propagation~\cite{mechanicalWaveVelocities2024} and site-specific waveform features at the chest surface~\cite{lin2018locationSpecific}.
Whereas conventional rate-based bio-radar summarizes motion by its dominant rhythms, Holographic Bio-Radar combines high spatial resolution with temporal waveform fidelity to distinguish local mechanical events by their waveform shape and compare their timing across sites~\cite{Zhang2022FineHeartbeat,xu2021cardiacwave,ren2026synchronized,zhu2026multisiteptt}.

\subsection{Scope and Organization}
\label{sec:intro_scope}

This survey examines methods for cardiopulmonary monitoring in terms of the anatomical sites they resolve, the waveform detail they preserve, and the physiological interpretations their measurements support~\cite{Li2013ReviewDopplerRadar,Cardillo2020MIMOReview,ren2024noncontact,Zhang2022FineHeartbeat,xu2021cardiacwave}.
Fig.~\ref{fig:holographic_bio_radar} illustrates cardiac motion at distinct precordial sites, respiratory motion of the chest and abdomen, and radar placement in five potential application settings. Table~S1 in the supplementary material lists the abbreviations used in this survey.

We relate the physiological and electromagnetic foundations to methods for spatial discrimination and temporal waveform recovery, then examine hardware platforms, datasets, and emerging applications. Three questions guide this review.
\begin{enumerate}
\item First, what physiological and electromagnetic principles make Holographic Bio-Radar sensing possible?
This question concerns physiological principles, including cardiopulmonary motion mechanisms, thoracic heterogeneity, and the relationship between spatial and temporal resolutions of cardiopulmonary activities, as well as electromagnetic principles, including multi-point thoracic motion models and theoretical sensing limits.
\item Second, how can radar systems extract fine-grained physiological information from noisy and mixed measurements?
This question involves both spatial processing, such as beamforming and direction-of-arrival (DOA) processing, and temporal processing, such as displacement estimation from slow-time phase, respiration--heartbeat separation, and random body motion (RBM) suppression~\cite{LiLin2008RBM,Zhang2022FineHeartbeat,xu2021cardiacwave}.
\item Third, how can Holographic Bio-Radar sensing be translated into practical systems and applications?
This question involves hardware system design, multimodal reference systems, dataset construction, and clinical interpretation.
\end{enumerate}

This survey is structured as a progression from the motivation and physical basis of Holographic Bio-Radar sensing, through the methods and resources needed to realize it, to its applications, limitations, and future directions.

\begin{figure}[!t]
    \centering
      \begingroup
  \let\FinishRoadmap\endgroup
  \newcommand{\MapNumber}[2]{\ref{#1}}
\newcommand{\MapTitle}[3]{Section~\MapNumber{#1}{#2}\enspace #3}
\newcommand{\MapEntry}[3]{\MapNumber{#1}{#2}\enspace #3}

\begin{tikzpicture}[
  every node/.style={inner sep=0pt,outer sep=0pt,font=\rmfamily},
  heading/.style={font=\rmfamily\bfseries\fontsize{9.5}{10.4}\selectfont},
  entry/.style={anchor=west,font=\rmfamily\mdseries\upshape\fontsize{9}{10}\selectfont},
  question/.style={entry,font=\rmfamily\mdseries\itshape\fontsize{9}{10}\selectfont},
  border/.style={draw=black!48,rounded corners=2pt,line width=.36pt},
  connector/.style={draw=black!78,line width=.45pt},
  flow/.style={connector,-{Stealth[length=3.6pt,width=3pt]}}
]
\newcommand{\MapPanel}[4]{%
  \node[anchor=north west,minimum width=88mm,minimum height=#3mm] (#1) at #2 {};
  \begin{scope}
    \clip[rounded corners=2pt] (#1.north west) rectangle (#1.south east);
    \fill[black!13] (#1.north west) rectangle ([yshift=-5mm]#1.north east);
  \end{scope}
  \draw[border] (#1.north west) rectangle (#1.south east);
  \node[heading] at ([yshift=-2.5mm]#1.north) {#4};
}
\newcommand{\MapBar}[4]{%
  \node[anchor=north west,border,fill=black!13,heading,
        minimum width=#3mm,minimum height=5mm] (#1) at #2 {#4};
}
\newcommand{\MapRow}[3]{%
  \node[entry] at ([xshift=2mm,yshift=-#2mm]#1.north west) {#3};
}

\MapPanel{intro}{(0,0)}{13.5}
  {\MapTitle{sec:introduction}{I}{Introduction}}
\MapRow{intro}{7.3}{\MapEntry{sec:intro_background}{I-A}{Background, Motivation, Problem, and Challenges}}
\MapRow{intro}{11.1}{\MapEntry{sec:intro_scope}{I-B}{Scope and Organization}}

\MapPanel{found}{([yshift=-2.8mm]intro.south west)}{13.5}
  {\MapTitle{sec:foundation}{II}{Physiological and Electromagnetic Foundations}}
\MapRow{found}{7.3}{\MapEntry{sec:physiological_foundations}{II-A}{Physiological Foundations}}
\MapRow{found}{11.1}{\MapEntry{sec:electromagnetic_mapping}{II-B}{Electromagnetic Mapping and Signal Model}}

\MapPanel{methods}{([yshift=-2.8mm]found.south west)}{21.1}
  {\MapTitle{sec:technical}{III}{Technical Solutions}}
\MapRow{methods}{7.3}{\MapEntry{sec:spatial_fine_grained}{III-A}{Spatial Fine-Grained Sensing}}
\node[question] at ([xshift=5mm,yshift=-11mm]methods.north west)
  {Where on the thorax is the motion observed?};
\MapRow{methods}{15}{\MapEntry{sec:temporal_fine_grained}{III-B}{Temporal Fine-Grained Sensing}}
\node[question] at ([xshift=5mm,yshift=-18.7mm]methods.north west)
  {How does the local waveform evolve over a cycle?};

\MapBar{hardware}{([yshift=-4mm]methods.south west)}{47}
  {\MapTitle{sec:hardware}{IV}{Hardware Systems}}
\MapBar{data}{([xshift=3mm]hardware.north east)}{38}
  {\MapTitle{sec:datasets}{V}{Datasets}}

\MapPanel{apps}{([yshift=-4mm]hardware.south west)}{10.4}
  {\MapTitle{sec:applications}{VI}{Applications and Outlook}}
\MapRow{apps}{7.7}{\MapEntry{sec:clinical_applications}{VI-A}{Applications}}
\node[entry] (challenges) at ([xshift=32mm,yshift=-7.7mm]apps.north west)
  {\MapEntry{sec:application_challenges}{VI-B}{Challenges}};
\node[entry] (outlook) at ([xshift=65mm,yshift=-7.7mm]apps.north west)
  {\MapEntry{sec:application_outlook}{VI-C}{Outlook}};

\MapBar{conclusion}{([yshift=-2.8mm]apps.south west)}{88}
  {\MapTitle{sec:conclusion}{VII}{Conclusion}}

\draw[flow] (intro.south) -- (found.north);
\draw[flow] (found.south) -- (methods.north);
\coordinate (fork) at ([yshift=-2mm]methods.south);
\draw[connector] (methods.south) -- (fork);
\draw[flow] (fork) -| (hardware.north);
\draw[flow] (fork) -| (data.north);
\coordinate (merge) at ([yshift=2mm]apps.north);
\draw[connector] (hardware.south) |- (merge) -| (data.south);
\draw[flow] (merge) -- (apps.north);
\draw[flow,shorten <=1.3mm,shorten >=1.3mm] (challenges.east) -- (outlook.west);
\draw[flow] (apps.south) -- (conclusion.north);
\end{tikzpicture}
\FinishRoadmap
    \caption{Structure and organization of this survey on Holographic Bio-Radar.}
    \label{fig:structure_of_this_survey}
\end{figure}
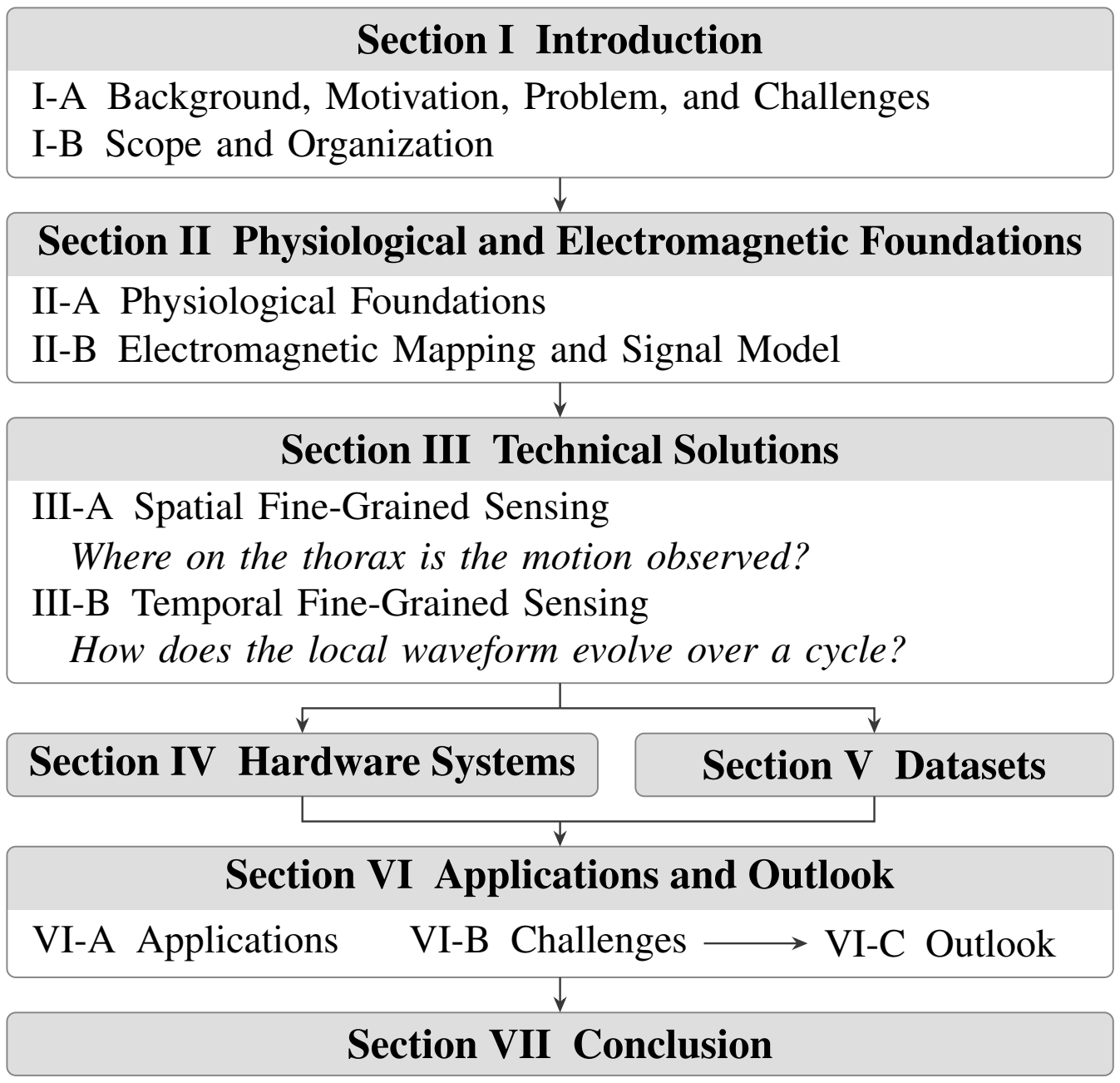

Fig.~\ref{fig:structure_of_this_survey} summarizes the survey structure. The remainder of this survey is organized as follows.
\begin{list}{\textbullet}{%
    \setlength{\leftmargin}{1em}%
    \setlength{\itemsep}{0pt}%
    \setlength{\parsep}{0pt}%
    \setlength{\topsep}{0pt}}
    \item Section~\ref{sec:introduction} establishes the problem: conventional vital-sign rate estimation does not capture the spatially localized motion and waveform details needed for rich physiological interpretation. It defines the survey's scope and the core questions the rest of the paper addresses.
    \item Section~\ref{sec:foundation} explains why spatial and temporal detail matter physiologically, then relates physiological motion to radar observations through the signal model. It provides the physiological and electromagnetic foundations for the contents reviewed next, bridging the sensing problem to its technical formulation.
    \item Section~\ref{sec:technical} reviews technical solutions. It organizes approaches into spatial fine-grained sensing--where physiological motion is observed--and temporal fine-grained sensing--what waveform detail or events can be recovered. 
    \item Section~\ref{sec:hardware} summarizes representative hardware systems, with emphasis on spatial-resolution enhancement and integration with reference sensing modalities.
    \item Section~\ref{sec:datasets} discusses what data are needed to develop and evaluate technical methods: raw radar signals, synchronized reference measurements, and sufficient subject, scenario, and annotation diversity.
    \item Section~\ref{sec:applications} covers applications and outlook, discussing what the sensing capabilities may enable, particularly in clinical applications, and what still prevents practical applications--such as limited understanding of physiological mapping, limited signal-processing robustness, and data scarcity. Its outlook connect those gamps with research priorities, linking the application discussion back to the foundations, methods, hardware, and datasets.      
    \item Section~\ref{sec:conclusion} concludes this survey.  
\end{list}

\section{Physiological and Electromagnetic Foundations}
\label{sec:foundation}
Holographic Bio-Radar sensing connects two physical domains: cardiopulmonary activity inside the body and electromagnetic (EM) measurements outside it~\cite{BoricLubecke2016DopplerRadar,Li2013ReviewDopplerRadar}.
Respiration and heartbeat first produce a spatially heterogeneous field of thoracic motion; the radar then converts that motion into changes in delay, phase, Doppler, and spatial response.
This cascade can be summarized as

\begin{subequations}
\label{eq:phys_motion_radar_mapping}
\begin{align}
\underbrace{\mv z(t)}_{\text{physiological activities}}
&\xrightarrow{\;\mathcal G_{\rm phy}\;}
\underbrace{\mv u(t)}_{\text{distributed thoracic motion}}
\xrightarrow{\;\mathcal G_{\rm em}\;}
\underbrace{\mv y(t)}_{\text{radar measurements}},
\label{eq:phys_motion_radar_mapping_a}\\
\mv u(t)
&=\mathcal G_{\rm phy}(\mv z(t))
=
\left[
u_1(t),u_2(t),\ldots,u_P(t)
\right]^T,
\label{eq:phys_motion_radar_mapping_b}\\
\mv y(t)
&=\mathcal G_{\rm em}\!\left(\mv u(t),\mv s(t)\right)+\mv n(t).
\label{eq:phys_motion_radar_mapping_c}
\end{align}
\end{subequations}

Here, $\mv z(t)$ represents the latent cardiopulmonary activities, $\mv u(t)$ collects the displacements of $P$ thoracic regions, $\mv s(t)$ is the transmitted waveform, and $\mv y(t)$ is the radar observation corrupted by noise $\mv n(t)$.
The physiological operator $\mathcal G_{\rm phy}$ captures how internal activity propagates to the thoracic surface, whereas the electromagnetic operator $\mathcal G_{\rm em}$ captures how the radar encodes that surface motion.
This section explains both mappings: Section~\ref{sec:foundation} first establishes why spatial and temporal detail are physiologically coupled and then develops an extended-target MIMO observation model that formalizes the inference problem addressed by the techniques reviewed in Section~\ref{sec:technical}. 

\begin{figure*}[t]
    \centering
    \setlength{\abovecaptionskip}{2pt}
    \includegraphics[trim=0bp 20bp 0bp 0bp,clip,width=\textwidth]{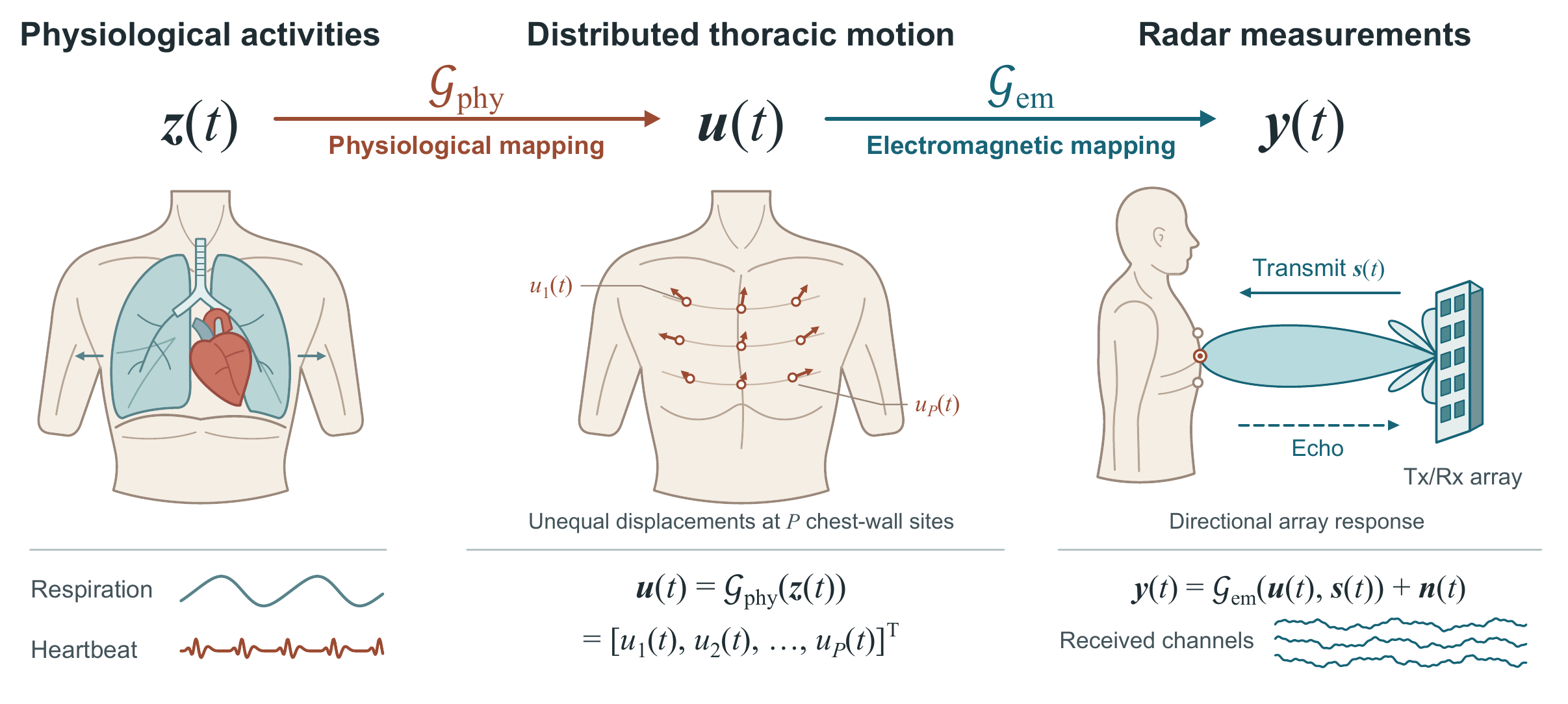}
    \caption{Two successive mappings in Holographic Bio-Radar sensing [Eq.~\eqref{eq:phys_motion_radar_mapping}].
    The physiological mapping $\mathcal G_{\rm phy}$ links physiological activity $\mv z(t)$ to spatially distributed thoracic motion $\mv u(t)$.
    The electromagnetic mapping $\mathcal G_{\rm em}$ uses the transmitted waveform $\mv s(t)$ to encode these motions into noisy radar measurements $\mv y(t)$. Tx and Rx denote transmit and receive antennas.}
    \label{fig:physiological_electromagnetic_mapping}
\end{figure*}

\subsection{Physiological Foundations}
\label{sec:physiological_foundations}

\subsubsection{Cardiopulmonary Motion and Thoracic Heterogeneity}
Cardiopulmonary activity does not appear at the body surface as the motion of a single point.
Respiration produces comparatively large, low-frequency motion through lung expansion, diaphragm displacement, and rib-cage deformation\cite{Cala1996ChestWall,Aliverti2001Compartmental,Aliverti2003OEP}.
Heartbeat produces weaker and more localized vibrations associated with myocardial contraction, blood ejection, vascular pulsation, and mechanical propagation through thoracic tissue~\cite{Fan2024ChestWallMotionModel}.

The resulting surface motion is spatially heterogeneous.
Amplitude, phase, and waveform morphology vary across the thorax because anatomical structures and tissue paths transmit cardiopulmonary motion differently~\cite{Cala1996ChestWall,Aliverti2001Compartmental}.
Regions near the heart may emphasize cardiac components, whereas abdominal or peripheral thoracic regions may be dominated by respiration.
Each region also contributes a different reflectivity, propagation path, and line-of-sight motion component to the radar echo.
Radar observes the superposition of these processes rather than either source in isolation.
Consequently, a single unresolved return can mix physiologically distinct waveforms, distort their morphology, and obscure weak cardiac events.
This observation motivates the transition from single-point rate estimation to spatially resolved thoracic sensing~\cite{Zhang2022FineHeartbeat,xu2021cardiacwave}.

\subsubsection{Spatiotemporal Resolution Coupling in Physiological Information}
The spatiotemporal coupling arises from two successive mappings in \eqref{eq:phys_motion_radar_mapping} and Fig.~\ref{fig:physiological_electromagnetic_mapping}: physiological activities generate distributed thoracic motions, and the radar electromagnetically maps those motions into measurements.
First, the mapping from physiology to thoracic motion is both spatially distributed and temporally structured.
Different thoracic locations can exhibit distinct motion amplitudes and waveform morphologies because they reflect different anatomical structures and mechanical transmission paths~\cite{Cala1996ChestWall,Aliverti2001Compartmental,Fan2024ChestWallMotionModel}.
For example, a cardiac cycle comprises multiple mechanical events, including atrial and ventricular contraction, blood ejection, and ventricular filling; these events involve different cardiac structures and can produce site-dependent vibration signatures at the chest surface~\cite{Fan2024ChestWallMotionModel,Zhang2022FineHeartbeat}.
Consequently, capturing the complete cardiac cycle requires sufficient temporal waveform fidelity to resolve its within-cycle events and spatial coverage to observe multiple informative thoracic sites, rather than relying solely on a single point or on the dominant heartbeat frequency~\cite{Zhang2022FineHeartbeat,xu2021cardiacwave}.

Second, the electromagnetic mapping couples these requirements at radar measurements.
When returns from multiple thoracic regions are unresolved, their local waveforms combine with different amplitudes and phases, changing the apparent morphology of the composite time series.
Spatial discrimination can therefore improve motion waveform recovery by isolating an informative region or by providing multiple observations for joint inference.
Conversely, spatial focusing alone is insufficient when sampling, coherent phase stability, or signal-to-noise ratio (SNR) cannot preserve short-duration mechanical events.
Carrier frequency, bandwidth, aperture, array geometry, sampling rate, and coherent observation time must consequently be selected as a joint spatiotemporal design~\cite{Richards2014FundamentalsRadar,LiStoica2009MIMORadar}.
This two-stage coupling provides the physical rationale for the taxonomy in Section~\ref{sec:technical}: spatial processing determines \emph{where} physiological motion is observed, while temporal processing determines \emph{what waveform and events} can be recovered there.

\subsection{Electromagnetic Mapping and Signal Model}
\label{sec:electromagnetic_mapping}

The distributed thoracic motion described above motivates an extended-target rather than a single-point representation of the thorax.
The following model makes the electromagnetic mapping $\mathcal G_{\rm em}$ in \eqref{eq:phys_motion_radar_mapping} explicit and provides a common physical basis for the spatial and temporal sensing methods reviewed in Section~\ref{sec:technical}.

\subsubsection{Multi-Point Thoracic Motion and Radar Observation Model}

\begin{figure}[htbp]
    \centering
    \setlength{\abovecaptionskip}{2pt}
    \includegraphics[width=\columnwidth]{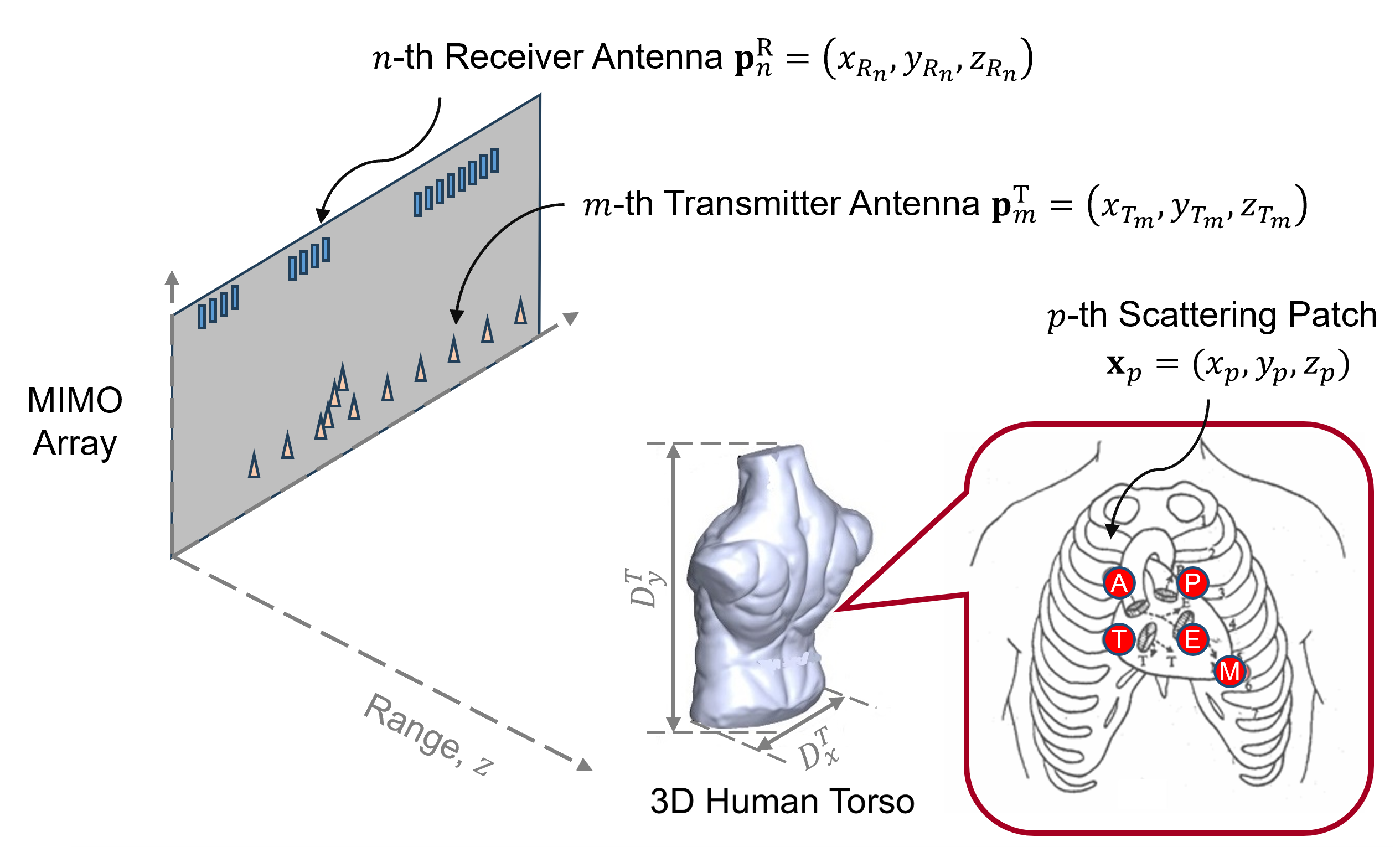}
    \caption{MIMO-radar-based physiological sensing, where the radar observes the motions of $P$ scattering patches distributed over the chest wall~\cite{ren2024noncontact}.}
    \label{fig:system_model}
\end{figure}

We consider a MIMO radar deployed in front of the human chest wall, as illustrated in Fig.~\ref{fig:system_model}.
The radar employs $M$ transmit antennas and $N$ receive antennas, while the chest-surface region of interest is discretized into $P$ elemental scattering patches.
The center of the $p$th patch is denoted by $\mv x_p$, and its local displacement during the $l$th slow-time interval is denoted by $u_p[l]$.
When $P=1$, the model reduces to the conventional point-target representation; when $P>1$, it captures spatially heterogeneous cardiopulmonary motion across different thoracic regions~\cite{ren2024noncontact}.

Under the stop-and-go assumption, the thoracic displacement is approximately constant within each pulse interval and evolves along slow time. 
Here, we retain the general physiological mapping introduced in \eqref{eq:phys_motion_radar_mapping} and describe the distributed chest-wall motion at the $l$th slow-time instant as
\begin{align}
\mv u[l]
&=\mathcal G_{\rm phy}\!\left(\mv z[l]\right)
=\left[u_1[l],u_2[l],\ldots,u_P[l]\right]^T,
\label{eq:discrete_thoracic_motion}
\end{align}
where $u_p[l]$ denotes the local displacement of the $p$th scattering patch induced by the underlying cardiopulmonary activity. This representation allows each patch to exhibit an arbitrary temporal waveform and therefore accommodates spatially varying amplitudes, phases, waveform morphologies, and other local mechanical characteristics without prescribing a particular heartbeat or respiration model~\cite{tamiya2021measurement,munck2020multichannel,taebi2019recent,ren2024noncontact,zhang2024mmtaa}.

Let $d_{mnp}^{0}$ denote the nominal bistatic propagation distance from the $m$th transmit antenna to the $p$th scattering patch and then to the $n$th receive antenna.
For an approximately colocated radar observing chest motion primarily along the line of sight, the round-trip path variation induced by $u_p[l]$ is approximately $2u_p[l]$, yielding
\begin{align}
\tau_{mnp}[l]
\simeq
\frac{d_{mnp}^{0}+2u_p[l]}{c},
\label{eq:tau_mnp}
\end{align}
where $c$ is the speed of light.
Thus, cardiopulmonary motion is encoded into the echo through both waveform delay and carrier-phase modulation.

The received baseband signal at the $n$th receive antenna can then be written in the generic form
\begin{align}
r_n[k,l]
={}&
\sum_{m=1}^{M}\sum_{p=1}^{P}
\alpha_{mnp}
 s_m\!\left(kT_{\rm s}+lT_{\rm e}-\tau_{mnp}[l]\right)
\nonumber\\
&\quad{}\times e^{-j2\pi f_c\tau_{mnp}[l]}
+w_n[k,l],
\label{eq:rnkl}
\end{align}
where $s_m(t)$ is the transmitted baseband waveform, $f_c$ is the carrier frequency, $\alpha_{mnp}$ is an effective complex coefficient that incorporates path loss, reflectivity, and geometry, and $w_n[k,l]$ denotes receiver noise.
Equation~\eqref{eq:rnkl} highlights the essential electromagnetic mapping: motions from spatially distributed thoracic regions modulate multiple propagation paths and are superimposed in the radar observations.

After collecting the measurements across receive channels, fast time, and slow time, let $\mv U=[\mv u[1],\ldots,\mv u[L]]$ collect the multi-point thoracic displacement waveforms over the observation interval. The radar measurements can then be compactly represented as
\begin{align}
\mv r
=
\mv S(\mv U)\mv\beta+\mv w,
\label{eq:compact_model}
\end{align}
where $\mv\beta$ contains the effective complex scattering coefficients of the $P$ patches, and $\mv S(\mv U)$ describes how the transmitted waveforms, sensing geometry, and distributed thoracic motions jointly determine the measurements.
This compact form retains the key distinction between a single unresolved scatterer ($P=1$) and spatially distributed thoracic sensing ($P>1$), while remaining independent of a particular physiological waveform model.

\subsubsection{Fine-Grained Sensing as a Parameter-Estimation Problem}

Equation~\eqref{eq:compact_model} provides a unified interpretation of Holographic Bio-Radar sensing as a structured inference problem in which physiological motion must be recovered in the presence of unknown scattering and propagation effects.
Conventional vital-sign sensing typically compresses the observations into a small set of global parameters, such as heartbeat and respiration rates. Holographic Bio-Radar sensing instead seeks richer quantities, including the multi-point displacement waveforms in $\mv U$, their local morphology, and the timing of physiological mechanical events.
Hence, the same physical observation model naturally describes the progression from rate-level estimation to waveform- and event-level inference without assuming a particular temporal form for the underlying motion.

The model also clarifies why spatial and temporal processing are coupled.
When returns from multiple thoracic regions are not spatially resolved, their local motions are coherently or noncoherently mixed and may distort weak physiological waveform features.
Spatial discrimination can isolate informative regions or provide multiple observations for joint inference, but accurate motion waveform recovery still requires sufficient signal-to-noise ratio, sampling fidelity, and phase coherence.
Holographic Bio-Radar sensing is therefore a distributed spatiotemporal inference problem rather than only a vital-sign rate-estimation problem.
This formulation motivates the spatial and temporal processing techniques reviewed in Section~\ref{sec:technical}.

\section{Technical Solutions}
\label{sec:technical}

Building on the physiological and electromagnetic foundations established in Section~\ref{sec:foundation}, this section reviews the technical approaches enabling Holographic Bio-Radar by recovering fine-grained physiological information from radar measurements. In the sensing chain of Fig.~\ref{fig:physiological_electromagnetic_mapping}, Section~\ref{sec:foundation} describes how physiological activities are mapped to distributed thoracic motions and then encoded into radar echoes, whereas Section~\ref{sec:technical} addresses the two corresponding inverse problems. The reviewed techniques are organized into two complementary dimensions: spatial fine-grained sensing determines \emph{where} physiological motion is observed by resolving different thoracic regions, while temporal fine-grained sensing determines \emph{what} waveform details and mechanical events can be recovered from these observations. These methods therefore form the algorithmic bridge from the physical sensing model in Section~\ref{sec:foundation} to the hardware, datasets, and applications discussed in Sections~\ref{sec:hardware}--\ref{sec:applications}.

\subsection{Spatial Fine-Grained Sensing: From Single Point to Multiple Points}
\label{sec:spatial_fine_grained}

\begin{figure*}[t]
    \centering
    \setlength{\abovecaptionskip}{2pt}
    \includegraphics[trim=0bp 12bp 0bp 0bp,clip,width=0.98\textwidth]{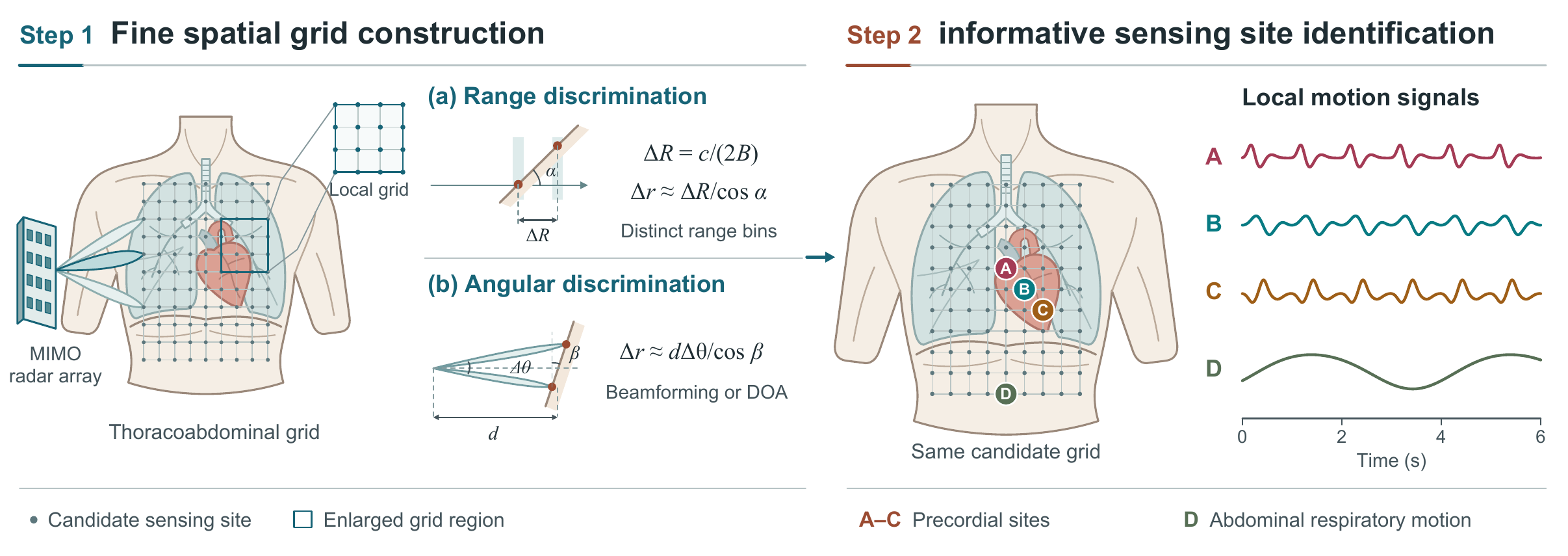}
    \caption{Spatial sampling and informative sensing site identification for Holographic Bio-Radar.
    Step~1 constructs a thoracoabdominal grid. Insets (a) and (b) show how different range bins and arrival angles, respectively, allow the radar to distinguish neighboring sites. 
    Step~2 identifies three distinct precordial sites (A--C) and an abdominal site (D). On the same 6-s time axis, the signals show six cardiac cycles with site-dependent waveform shapes at A--C and 1.5 respiratory cycles at D.}
    \label{fig:spatial_fine_grained_framework}
\end{figure*}

Spatial fine-grained sensing aims to resolve the spatial heterogeneity of physiological motion across the thoracic surface. Since different thoracic regions may exhibit distinct motion amplitudes, phases, and waveform characteristics, spatially unresolved echoes can mix site-specific physiological information and degrade subsequent waveform analysis. As illustrated in Fig.~\ref{fig:spatial_fine_grained_framework}, spatial fine-grained sensing can be viewed as two successive steps. First, the observed body surface is sampled on a fine grid of candidate sites that can span both the precordium and the abdomen. The radar resolution determines which neighboring sites can be distinguished. Second, physiologically informative \emph{sensing sites} are identified from these candidate grid points so that the radar signals associated with the most relevant thoracic regions can be selectively extracted and analyzed.

Following this two-step framework, the spatial sensing techniques reviewed in this subsection can be organized according to their roles in the sensing process. Beamforming-based spatial focusing and DOA/near-field processing improve the spatial discrimination and localization capability of the radar, thereby enabling sufficiently fine spatial sampling of the thoracic surface for Step~1. Identification of physiologically informative sensing sites then implements Step~2 through signal-driven identification and anatomical prior-guided localization, with spatial alignment supporting correspondence between radar coordinates and body-surface sites. Together, these techniques determine \emph{where} physiological motion should be observed and provide spatially resolved signals for the temporal fine-grained sensing methods reviewed in Section~\ref{sec:temporal_fine_grained}.

\subsubsection{Beamforming-Based Spatial Focusing}
\label{Beamforming}

To realize the first step of spatial fine-grained sensing, a fundamental requirement is to improve the spatial discrimination and localization capability of the radar over the thoracic surface. A direct way to characterize this capability is through the spatial resolution on the thoracic surface. The two insets in Step~1 of Fig.~\ref{fig:spatial_fine_grained_framework} illustrate range discrimination (a) and angular discrimination (b). 

In the range dimension, different thoracic points can be distinguished when their reflections fall into different range bins. The nominal radar range resolution is
$\Delta R=c/(2B)$, where $c$ denotes the speed of light and $B$ denotes the signal bandwidth. When this resolution is projected onto the thoracic surface, the corresponding spatial resolution further depends on the sensing geometry. Specifically, it can be approximated as
\begin{equation}
    \Delta r_{\rm range}
    =
    \frac{c}{2B}
    \frac{1}{\cos\alpha},
\end{equation}
where $\alpha$ is the acute angle between the radial direction and the local surface tangent in the range--angle plane. Therefore, a larger signal bandwidth provides finer range discrimination, while the achievable spatial resolution over the thoracic surface also depends on the radar deployment geometry.
In the angular dimension, transmit or receive beamforming can distinguish echoes arriving from different directions. The corresponding spatial resolution on the thoracic surface depends on the radar angular resolution as well as the sensing geometry, including the radar-to-chest radial distance and the angle between the radar radial direction and the thoracic surface. Under the small-angle approximation, the projected angular spatial resolution can be expressed as
\begin{equation}
    \Delta r_{\rm angle}
    =
    d\Delta\theta
    \frac{1}{\cos\beta},
\end{equation}
where $d$ is the radar-to-surface distance, $\Delta\theta$ is the angular resolution in radians, and $\beta=\pi/2-\alpha$ is the angle between the same surface tangent and the cross-range direction. Hence, finer angular resolution, a shorter sensing distance, and a more favorable radar-to-chest geometry jointly improve spatial discrimination over the thoracic surface.

The range- and angle-domain resolution capabilities jointly determine how finely the thoracic surface can be spatially discriminated. In particular, angular discrimination can be enhanced by exploiting the antenna-array aperture through beamforming. Digital beamforming performs phase compensation across the received signals of different virtual channels, enabling coherent combination of echoes from a desired spatial direction and thereby achieving spatial focusing~\cite{krim1996two,liu2026mmjepa,wang2023vital}. Fan et al.~\cite{fan2023radiofrequency} employed beamforming to spatially focus the received radar echoes at the cardiac region, thereby enhancing the SNR of cardiac micro-motion signals. Chen et al.~\cite{chen2022contactless} combined a two-dimensional antenna array with frequency-modulated continuous-wave (FMCW) radar to obtain three-dimensional (3D) information from radio-frequency (RF) reflections and subsequently employed 3D beamforming to spatially focus cardiac-motion signals.

\subsubsection{Direction-of-Arrival and Near-Field Processing}
The surface vibrations of the chest wall generated by different chambers of the heart and lungs are inherently site-dependent, providing more localized and detailed information about physiological changes. For different scattering points, the DOA technique provides a method for angular discrimination by exploiting phase differences across antenna elements. However, classical DOA assumes that the target is located in the far-field region ($R> 2D^{2} /\lambda $, where $R$ is the target distance, $D$ is the antenna aperture, and $\lambda$ is the wavelength), which is not satisfied in close-range physiological sensing scenarios, leading to significant phase error. Therefore, near-field calibration is thus required to accurately estimate target positions. Ren et al. \cite{ren2024noncontact} developed a multi-point vital sign monitoring system based on mmWave MIMO radar. They employed DOA estimation to separate reflections from multiple chest regions and introduced near-field calibration to compensate for phase errors caused by the violation of far-field assumptions in close-range physiological sensing scenarios, thereby improving the accuracy of spatial localization.

\subsubsection{Identification of Physiologically Informative Sensing Sites}
\label{sec:key_feature_point_identification}
After candidate sensing sites have been resolved, the second step is to identify those whose motion signals provide useful information for the physiological task of interest.
Here, \emph{informative sensing sites} refer to measurement locations selected according to physiological signal characteristics or anatomical relevance.

Existing approaches address this identification problem through signal-driven identification and anatomical prior-guided localization.
For cardiac monitoring, a strong radar reflection alone does not establish that a location contains informative cardiac motion, since its signal may be dominated by respiration or other interference~\cite{chen2022contactless}.
Chen et al.~\cite{chen2022contactless} used periodicity-based pattern matching to retain voxels with recurring cardiac-motion signatures, followed by spatially constrained K-means clustering to combine similar signals.
Zhang et al.~\cite{zhang2025high} selected and tracked informative sensing sites using a two-peak cardiac template and derivative-free optimization, with template-fitting error guiding spatial searches.
For anatomically specified measurements, Ren et al.~\cite{ren2024noncontact} aligned radar coordinates with five predefined auscultation sites using the measured positions of seismocardiography (SCG) sensors, establishing correspondence for multimodal validation.
Yang et al.~\cite{yang2026automatic} automated site localization by adaptively fusing heartbeat-to-respiration energy ratio, spatial loading from singular value decomposition in the heartbeat band, and multi-scale local contrast.
Anatomical constraints enabled one-to-one assignment to five auscultation regions while limiting spatial clustering.
In 100 simulated trials, the method achieved a 97.4\% point hit rate and 2.34~cm mean localization error.
These results rely on prescribed anatomical locations and enhanced heartbeat amplitudes near target sites; human-subject validation remains necessary.

Together, signal-driven identification and anatomical prior-guided localization provide informative spatial inputs for subsequent motion waveform recovery and physiological interpretation.

\subsection{Temporal Fine-Grained Sensing: From Vital-Sign Rate Estimation to Waveform Analysis}
\label{sec:temporal_fine_grained}

Temporal fine-grained sensing aims to achieve high-fidelity acquisition of site-specific motion waveforms from the chest-wall site identified by the spatial fine-grained sensing reviewed in Section~\ref{sec:spatial_fine_grained}, and on this basis to interpret the key physiological events within the cardiopulmonary activity cycle, ultimately constructing a radar-driven cardiopulmonary waveform interpretation framework.
Temporal fine-grained sensing consists of two steps: \textit{1) motion waveform recovery} and \textit{2) physiological interpretation}. 
The two steps are closely related to the process described in Eq.~\eqref{eq:phys_motion_radar_mapping}. 
Motion waveform recovery estimates thoracic motion waveforms $u(t)$ from radar measurements $y(t)$, which corresponds to the electromagnetic inverse problem associated with $\mathcal G_{\rm em}$.
High-fidelity respiratory and heartbeat time series are acquired in this step via displacement estimation, respiration--heartbeat separation, and RBM suppression.
On this basis, physiological interpretation further achieves event-level understanding of the time-series physiological signals. 
Specifically, it identifies the physiological activities $z(t)$ from thoracic motion waveforms $u(t)$, a process corresponding to the physiological inverse problem associated with $\mathcal G_{\rm phy}$.
This step includes radar cardiogram (RCG) interpretation and ECG-like waveform generation. The RCG represents cardiac micro-motions over time.
The former interprets RCG into key cardiac mechanical events incorporating synchronized ECG or prior knowledge of the cardiac cycle, while the latter generates clinically familiar ECG-like waveforms to leverage existing clinical diagnostic workflows.
Motion waveform recovery provides accurate input for physiological interpretation; physiological interpretation serves as a key bridge connecting radar signal processing and clinical applications, and is also the ultimate goal of temporal fine-grained sensing.

\subsubsection{Motion Waveform Recovery}
Motion waveform recovery involves three closely related tasks: displacement estimation, respiration--heartbeat separation, and random body motion suppression.
Time-series motion signals extracted by radar generally contain multiple components, including target motions, clutter, interference, and noise. In this context, clutters and interference can be collectively regarded as unwanted signal components, encompassing respiratory motion, random body motion, and multipath propagation effects. 
However, in practical scenarios where the radar is positioned close to the target, multipath reflections are typically much weaker than the direct-path signal. 
Similarly, noise is generally not the dominant limiting factor when the target is within a short sensing range and the SNR is sufficiently high. 
Therefore, this section focuses on the fundamental tasks of displacement estimation, respiration–heartbeat separation, and random body motion suppression.
Among these three tasks, displacement estimation serves as the fundamental information source for subsequent physiological activity analysis.
However, the estimated displacement signal usually contains superimposed respiratory and cardiac components and is often contaminated by RBM. 
Respiratory signals can obscure weak cardiac signals, while RBM introduces non-stationary, high-amplitude disturbances that can severely mask weak physiological micro-motions.
Therefore, further separation of the respiratory and heartbeat components and suppression of RBM are required to isolate cardiopulmonary activities and enable accurate physiological assessment.
\begin{itemize}
\item \textbf{Displacement estimation.}
Displacement estimation exploits the phase modulation induced by chest-wall displacement to characterize radial cardiopulmonary motion. The demodulated phase can be expressed as:

\begin{equation}
    \phi (t)=4\pi \frac{d(t)}{\lambda } 
\end{equation}
where $d(t)$ is the distance between the radar and the position where reflection occurs, which consists of the fixed distance and the displacement caused by chest-wall movements. 
For single-tone continuous-wave (CW) radar, the slow-time phase is typically extracted directly from the baseband in-phase and quadrature (I/Q) signals. 
For FMCW radar, a fast Fourier transform (FFT) is first applied along fast time to the intermediate-frequency (IF) signal to separate reflections from different distances into corresponding range bins.
The complex value at the target range bin is then selected to form a slow-time sequence, and its phase variation over slow time is extracted. \footnote{The slow-time sequence is constructed by extracting one chirp (at the target range bin) per frame. 
Thus, the slow-time axis is formed across multiple frames rather than by the consecutive chirps within a single frame as in traditional FMCW radar processing.}
Although the echo phase can represent chest-wall displacement, accurately recovering it remains a key challenge.
Early phase demodulation methods for Doppler radar-based vital sign sensing relied on the small-angle approximation\cite{droitcour2004range} to linearize the nonlinear received signal. 
However, the linearized sensitivity is determined by the static phase, which varies with target distance and leads to  alternating optimum and null points\cite{droitcour2004range}. 
To address this issue, Park et al. proposed an arctangent demodulation method with direct-current (DC) offset compensation based on the quadrature receiver. Under proper DC offset compensation and I/Q imbalance correction, combining the two orthonormal channels enables accurate phase demodulation independent of target position \cite{park2007arctangent}. 
However, direct phase demodulation requires phase unwrapping when the recovered phase exceeds the principal value range $[-\frac{\pi }{2},\frac{\pi }{2} ]$. 
This is especially a problem when random body motion exists. To overcome the limitation of arctangent demodulation, the extended differentiate-and-cross-multiply (DACM) algorithm was proposed to avoid the phase unwrapping problem\cite{lin2017cardiac}.

\item \textbf{Respiration--heartbeat separation.} 
Related studies have shown that the normal human respiratory frequency range is 0.27–0.33 Hz, and the heartbeat frequency range is 1–1.67 Hz\cite{32}. 
Accordingly, \textit{frequency-domain filtering} provides a straightforward approach by predefining these frequency bands \cite{zhaoMicrowave2025}, whereas \textit{signal decomposition and reconstruction methods} (e.g., empirical mode decomposition (EMD) and variational mode decomposition (VMD)) decompose the signal into multiple components and then select or combine them to reconstruct the corresponding physiological signals according to their dominant frequencies, instantaneous frequencies, or other spectral characteristics \cite{zhu2019vital,dragomiretskiy2013variational,wu2021heart,ding2017noncontact,sun2019application,HuangMicrowave2024}.
Beyond these approaches, polynomial fitting estimates the slowly varying respiratory trend and then subtracts it to preserve the cardiac waveform\cite{6490447}, whereas second-order differencing enhances cardiac micro-motion and suppressing low-frequency respiration\cite{chen2022contactless,liu2026mmjepa}. 
The aforementioned methods primarily distinguish respiration and heartbeat according to differences in time scales or spectral characteristics. 
Therefore, the most critical limitation hindering the separation performance of these methods is that respiratory harmonics may coincide with the heartbeat frequency \cite{ren2021vital}.
This limitation have motivated \textit{data-driven approaches} that learn nonlinear signal representations directly from radar measurements. 
Zhang et al.\cite{Zhang2022FineHeartbeat} revealed  that heartbeat is nonlinearly mixed with respiration and proposed a variational encoder--decoder (VED) model that learns the nonlinear mapping from raw complex I/Q signals to the reference heartbeat waveform, enabling robust fine-grained heartbeat waveform recovery.
\item \textbf{Random body motion suppression.} 
In practical long-term physiological monitoring, RBM, which is typically centimeter-scale, is inevitable and can obscure millimeter-scale cardiopulmonary chest-wall motion, while large translations can cause range-bin migration and disrupt continuous signal extraction.
To address this issue, researchers have developed a series of methods to mitigate RBM interference and obtain reliable physiological signals for practical applications \cite{gu2013hybrid, LiLin2008RBM, Changzhi2008complex, rudrappa2020vital,yang2020vital,dai2022remote}.
\textit{Hardware-based methods} either exploit cross-view phase relationships of RBM among multiple radars for differential or joint compensation, or use auxiliary sensors to independently measure gross motion and convert it into a phase compensation signal, thereby suppressing RBM while preserving cardiopulmonary micro-motions.
Li et al. deployed two radars on the front and back of the human body and employed a complex-signal demodulation approach for RBM interference cancellation\cite{Changzhi2008complex,LiLin2008RBM}. 
In \cite{6082424} and \cite{7748527}, similar approaches based on two radars  were demonstrated. 
Gu et al. \cite{gu2013hybrid} developed a hybrid radar–camera system in which camera-measured body motion is fed back to the radar for phase compensation and RBM cancellation.
However, hardware-based approaches inevitably increase system complexity and cost. 
\textit{Signal processing-based methods} suppress RBM by exploiting differences in waveform patterns, time-frequency characteristics, or spatial correlations between body-motion and physiological components\cite{ren2023tracking,lv2018doppler,zhang2021contactless,li2023motion}.
Li et al. \cite{li2023motion} used four-dimensional (4D) imaging radar to acquire multi-point micro-motions in the chest and abdomen, and constructed a joint blind source separation framework to analyze the data correlation between chest-abdomen sub-regions to suppress random body motion interference.
For back-and-forth large-scale RBM, Lv et al. \cite{lv2018doppler} applied polynomial fitting to the near-zero-velocity segments at the turning points of severe body swaying to remove the low-velocity RBM, thereby extracting a clean physiological template, and then applied a matched filter to extract the respiration and heartbeat spectra. 
For large-scale translational movements, Ren et al. \cite{ren2023tracking} combined Kalman-filter-based tracking with a range-spread human-subject model to estimate chest displacement along the moving target’s trajectory and compensate for gross body motion, enabling respiration estimation during movement.
Transient RBM, such as coughing or involuntary limb movements, is difficult to model and can overlap spectrally with cardiopulmonary motion. Residual body motion may still obscure weak physiological signals, making it difficult to meet the requirements of Holographic Bio-Radar. 
To address these limitations, recent studies have turned to \textit{deep learning} to capture complex motion patterns and learn robust representations for RBM suppression.
For example, Liu et al. \cite{liu2026mmjepa} proposed mmJEPA-ECG, in which a Physiology-Oriented Self-Supervised Pretraining stage builds on a joint embedding predictive architecture (JEPA) with domain-informed masking and heart-rate consistency, forcing the encoder to extract posture-invariant cardiac dynamics.
\end{itemize}

\subsubsection{From Radar Signals to Physiological Interpretation}
\label{sec:physiological-interpretation}

Physiological interpretation aims to further parse the the time-series mechanical motion signals into event-level information with clear physiological significance. 
It consists of two paths. 
The first is to interpret the RCG by incorporating synchronized ECG or prior knowledge of the cardiac cycle.
This path directly interpreting the cardiac mechanical events corresponding to RCG fiducial points (e.g., valve opening/closing, isovolumetric contraction). 
Synchronized ECG, as the gold standard for cardiac monitoring, can provide event labels and temporal alignment references for RCG fiducial points. 
The second path is to generate ECG-like waveforms so as to enable waveform interpretation using clinical diagnostic workflows.

\begin{itemize}
\item \textbf{RCG interpretation.}
RCG interpretation mainly aims to establish the correspondences between RCG waveform features (including fiducial points and waveform segments) and underlying cardiac mechanical events.
Wang et al.\cite{6490447} used an extended DACM algorithm to recover cardiac-related phase motion from Doppler radar signals and further applied median filtering and polynomial fitting to suppress respiration-induced interference, thereby advancing radar-based cardiac monitoring from heart-rate estimation to one-dimensional cardiac-motion waveform reconstruction. 
Based on known ventricular-volume variation patterns, RCG fiducial points corresponding to the onset of atrial and ventricular contraction were then identified.
Aardal et al.\cite{aardal2013detecting} used an on-body 1 GHz CW radar to extract time-varying phase and instantaneous-frequency waveforms through phase estimation and DC-offset cancellation. 
By comparing these waveforms with synchronized ECG and cardiac-cycle knowledge, they suggested that phase waveform mainly reflects ventricular volume changes, whereas instantaneous-frequency peaks are more closely associated with fast mechanical events such as valve opening and closing.
Accordingly, different radar waveform segments were interpreted as cardiac mechanical events, including ventricular ejection, ventricular filling, and atrial contraction.
Dong et al.\cite{dong2019doppler} applied random sample consensus-based compensation to suppress DC offsets and interference in 24 GHz Doppler radar I/Q signals, from which a cardiac displacement waveform can be obtained.
By relating RCG fiducial points to ECG fiducial points and atrial/ventricular volume changes, they showed that RCG can provide timing information associated with P-wave, QRS complex, and T-wave while reflecting cardiac mechanical motion beyond ECG. 
Fan et al.\cite{fan2023radiofrequency} further extended such mechanical-waveform interpretation by deriving high-SNR Doppler cardiograms and radiofrequency Doppler echocardiograms and comparing them with synchronized ECG and tissue Doppler echocardiography. 
This enabled radar waveform segments and velocity patterns to be associated with cardiac mechanical phases such as isovolumetric contraction, rapid ejection, reduced ejection, and diastolic motion.

\item \textbf{ECG-like waveform generation.}
The ECG-like waveforms provided a more standardized and clinically familiar representation of cardiac activity.
To this end, recent studies have further explored ECG-like waveform generation. Supplementary Table~S2 compares the inputs and architectures of ECG-like waveform generation methods, including generative adversarial network (GAN) and ordinary differential equation (ODE) models. Common waveform metrics include the Pearson correlation coefficient (PCC) and root mean square error (RMSE).

\textit{Physiological basis.}
Cardiac electrical excitation originates from pacemaker cells in the sinoatrial node and propagates sequentially through the atria and ventricles, initiating myocardial contraction, valvular motion, and blood ejection\cite{bers2001excitation,bers2002cardiac}.
The resulting mechanical vibrations propagate through thoracic tissues to the body surface, where they can be captured by radar as subtle chest-wall motions\cite{6490447}.
This excitation--contraction coupling provides the physiological basis for learning a correspondence between RCG and ECG. The radar measures chest-wall motion, and the model infers the electrical waveform from the mechanical response.

\textit{Deterministic ECG-Like Waveform Reconstruction.}
These methods map each radar input to a single predicted waveform.
Yamamoto et al.~\cite{yamamoto2020ecg} extracted heartbeat segments from band-pass-filtered Doppler I/Q signals and reconstructed the waveform with a convolutional neural network (CNN) coupled to a long short-term memory (LSTM) network. Toda et al.~\cite{toda2021ecg} instead applied a CNN to a two-dimensional representation of the first derivative of chest-wall displacement.
CardiacWave reconstructs ECG-like waveforms by mapping fine-grained temporal features of the cardiac-mmWave scattering effect (CaSE) through an attention-enhanced LSTM \cite{xu2021cardiacwave}.
Chen et al. \cite{chen2022contactless} encode the spatiotemporal features of 4D cardiac-motion measurements from their mmWave ECG (MMECG) dataset with CNNs and Transformers and reconstruct ECG-like waveforms through a temporal convolutional network (TCN) decoder.
Wu et al.~\cite{wu2023contactless} used short-time Fourier transform (STFT) spectra of chest displacement to separate respiratory and cardiac components. Their two decoders reconstructed ECG and respiration spectra, from which the corresponding waveforms were recovered by inverse STFT.

\textit{Generative ECG-Like Waveform Reconstruction.}
Generative models have been introduced to capture the uncertainty, morphological diversity, and pathological variability in radar-to-ECG translation.
RS2ECG~\cite{wang2023ecg} used a conditional GAN with contrastive learning to preserve cardiac morphology when reconstructing ECG-like waveforms from corrected heartbeat amplitude and phase.
Subsequent studies further incorporated attention mechanisms into adversarial frameworks \cite{jin2025reconstructing}.
ECGDiff used radar-conditioned iterative denoising~\cite{feghoul2024ecgdiff}. AirECG added ECG calibration guidance to cross-domain diffusion for healthy individuals and patients with abnormal rhythms or waveforms~\cite{zhao2024airecg}.
Physiological priors can also guide reconstruction. In radarODE~\cite{zhang2025radarode}, an ODE decoder constrained ECG morphology to improve robustness to noise and body motion when reconstructing waveforms from single-cycle RCGs in the MMECG dataset~\cite{chen2022contactless}. With heart-rate consistency as a constraint, mmJEPA-ECG~\cite{liu2026mmjepa} learned posture-robust cardiac features from unlabeled radar data and used them to condition a diffusion model.

\textit{Performance evaluation.}
The performance evaluation of ECG-like waveform generation generally focuses on whether the reconstructed waveforms preserve physiologically meaningful ECG morphology and clinically relevant timing. At the waveform level, reconstructed ECG-like waveforms are commonly evaluated by their similarity to reference ECG using metrics such as the PCC and RMSE. At the event level, it is necessary to evaluate whether ECG fiducial points and ECG intervals can be accurately recovered, using metrics such as R–R, P–R, and Q–T interval errors, QRS duration errors, and peak timing errors.
\end{itemize}

In summary, existing studies advance radar-based cardiac monitoring through two complementary paths: interpreting RCG features as cardiac mechanical events and generating ECG-like waveforms for physiological interpretation.
RCG interpretation often relies on empirical fiducial point identification, whereas ECG-like waveform generation is constrained by the  learned mapping between mechanical and electrical activity.
The learned mapping may be affected by individual differences, posture changes, sensing location, body motion, and thoracic mechanical propagation. 
Therefore, although ECG-like waveform generation provides a clinically familiar representation of radar-measured cardiac activity, its physiological interpretability and diagnostic reliability still require further validation.
Synchronized multimodal validation across diverse subjects and pathological conditions is therefore needed to establish reliable mechanical-event identification.

\section{Hardware Systems}
\label{sec:hardware}

\begin{figure*}[t]
    \centering
    \includegraphics[width=\textwidth]{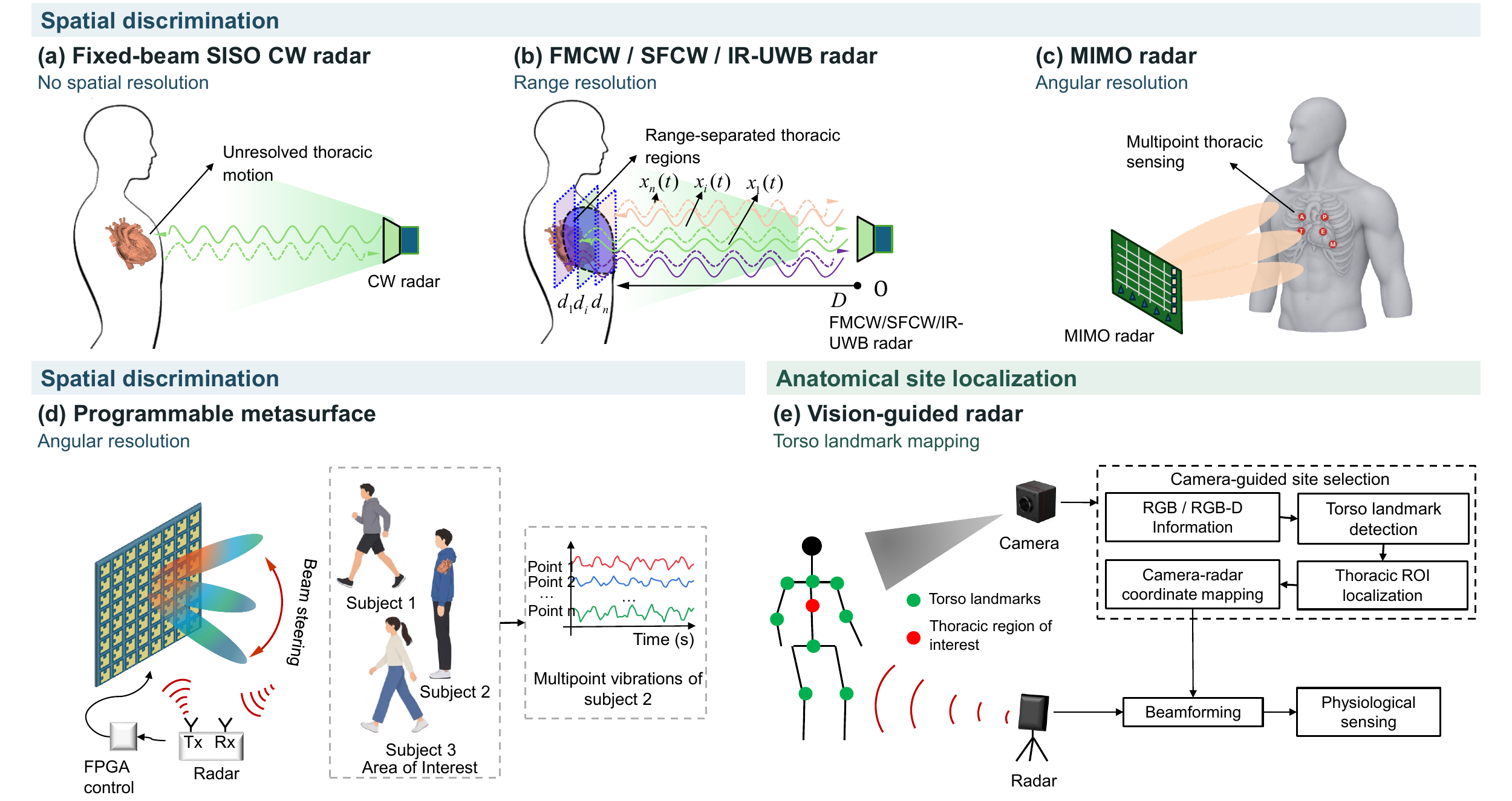}
    \caption{Hardware for holographic bio-radar. Panels (a)--(d) illustrate spatial discrimination by comparing an unresolved baseline with systems that separate echoes by range or angle. Panel (e) illustrates anatomical site localization for directing the radar beam to a selected site on the chest.
    (a) A fixed-beam SISO CW radar records a composite echo from the illuminated thoracic region.
    (b) FMCW, SFCW, and IR-UWB radars separate echoes from thoracic regions at different ranges.
    (c) A MIMO array uses beamforming to distinguish chest-wall sites at different angles.
    (d) An FPGA-controlled programmable metasurface steers the beam toward selected subjects. The traces illustrate the intended site-specific measurements on subject~2. Resolving those sites requires sufficiently distinct spatial responses.
    (e) A vision-guided system detects torso landmarks in RGB or RGB-D images and maps the selected thoracic region of interest (ROI) into radar coordinates to direct the beam.}
    \label{fig:hardware system}
\end{figure*}

The sensing systems reviewed here  as hardware foundations for Holographic Bio-Radar are grouped into two categories.
The first comprises spatial discrimination systems and anatomical site localization systems, while the second comprises systems that integrate radar with physiological reference modalities.
In the first category, spatial discrimination separates echoes from different thoracic regions by range or angle, and anatomical site localization identifies the anatomical site. Together, they support the estimation of local displacement $u_p(t)$ from radar measurements $\mv y(t)$ under the electromagnetic mapping $\mathcal G_{\rm em}$ in Eq.~\eqref{eq:phys_motion_radar_mapping}.
In the second category, site-matched SCG provides a mechanical reference for the estimated motion, while synchronized ECG supplies timing landmarks for relating that motion to cardiac activity through the physiological mapping $\mathcal G_{\rm phy}$.
A multi-point thoracoabdominal vibration simulator complements these sensing systems by replaying prescribed displacements at known sites for repeatable validation.
Fig.~\ref{fig:hardware system} illustrates spatial discrimination and anatomical site localization, from single-input single-output (SISO) CW radar to systems that resolve or select individual sites. Table~\ref{tab:hardware_system} compares representative sensing platforms, their reference measurements, and the complementary validation platform.

\begin{table*}[ht]
  \centering
  \begin{threeparttable}
  \caption{Representative hardware platforms relevant to holographic bio-radar.}
  \label{tab:hardware_system}
  \footnotesize
  \setlength{\tabcolsep}{2.8pt}
  \renewcommand{\arraystretch}{1.02}
  \setlength{\aboverulesep}{0.3ex}
  \setlength{\belowrulesep}{0.4ex}
  \begin{tabularx}{\linewidth}{@{}>{\raggedright\arraybackslash}p{0.112\linewidth} Y
    >{\raggedright\arraybackslash}p{0.124\linewidth}
    >{\raggedright\arraybackslash}p{0.196\linewidth}
    >{\raggedright\arraybackslash}p{0.191\linewidth}@{}}
    \toprule
    \textbf{Study} & \textbf{Hardware configuration}\tnote{a} &
    \textbf{Spatial resolution}\tnote{b}\newline (az./el., deg) &
    \textbf{Reference sensor or device} & \textbf{Signal or quantity evaluated} \\
    \midrule
    \multicolumn{5}{@{}l}{\textit{Range-resolved radar}} \\
    Bao et al.~\cite{bao2026motion}
      & IWR6843, 60~GHz FMCW, 3.6~GHz BW, 1~Tx/1~Rx
      & 4.17~cm (range) & Wearable ECG patch & Heart rate \\
    \midrule
    \multicolumn{5}{@{}l}{\textit{MIMO radar}} \\
    Chen et al.~\cite{chen2022contactless}
      & AWR1843, 77~GHz FMCW, 3.32~GHz BW, 3~Tx/4~Rx, 200~frames/s
      & $14/57$ & ECG electrodes & ECG waveform and timing \\
    Ren et al.~\cite{ren2024noncontact,ren2026synchronized}
      & MMWCAS-RF-EVM, four AWR2243 chips, 77~GHz FMCW, 3.38~GHz BW, 12~Tx/16~Rx
      & $1.4/18$ & ECG electrodes and five SCG sensors & Cardiac timing and local chest-wall vibration \\
    Li et al.~\cite{li2023motion}
      & IMAGEVK-74, 67~GHz SFCW, 0.5~GHz BW, 20~Tx/20~Rx, 30~frames/s
      & $6.7/6.7$ & ECG electrodes & Heartbeat \\
    Dai et al.~\cite{9439202}
      & MMWCAS-RF-EVM, four AWR2243 chips, 77~GHz FMCW, 3.9~GHz BW, 12~Tx/16~Rx
      & $1.4/18$ & PPG sensor (respiratory device NS) & Heart rate and respiration \\
    Fan et al.~\cite{fan2023radiofrequency}
      & IWR1443BOOST, 76~GHz FMCW, 3.2~GHz BW, 3~Tx/4~Rx
      & $14/57$ & ECG electrodes and tissue Doppler ultrasound (respiratory device NS) & Cardiac timing, mechanical phases, and respiration \\
    \midrule
    \multicolumn{5}{@{}l}{\textit{Programmable metasurfaces}} \\
    Li et al.~\cite{li2023metaphys}
      & 10~GHz SISO FMCW, 1~GHz BW, $20\times20$ 1-bit reflective RIS with azimuth/elevation scanning
      & NS\tnote{c} & ECG electrodes (respiratory device NS) & Heartbeat and respiration \\
    Xia et al.~\cite{xia2023metabreath}
      & 5.8~GHz SISO CW, $6\times6$ 1-bit reflective space--time coding metasurface with directional harmonic channels
      & $13$ & NS & Respiration \\
    Li et al.~\cite{li2024multiperson}
      & 3.5~GHz SISO radar, $32\times32$ 1-bit reflective space--time coding RIS with near-field harmonic focusing
      & NS & HKH-11C respiration sensor and HKD-10C ECG sensor & Respiratory and heart rates \\
    Qiu et al.~\cite{qiu2024vision}
      & 14.5~GHz, $16\times16$ feed-network-driven, 1-bit radiating cells, eye tracker
      & NS & Respiratory belt and portable ECG & Respiratory and heartbeat waveforms \\
    Li et al.~\cite{li2025biometa}
      & 3.9~GHz reflective array, mechanically rotated cells, sequential chest focusing
      & 11
      & Wearable abdominal pressure sensor
      & Breathing rate during limb motion (mean error 0.5 breaths/min) \\
    \midrule
    \multicolumn{5}{@{}l}{\textit{Vision-guided radar}} \\
    Shokouhmand et al.~\cite{9767844}
      & AWR1443BOOST, 77~GHz FMCW, 3.99~GHz BW, 3~Tx/4~Rx, Azure Kinect DK
      & $14/57$ & NS & Respiratory and heart rates \\
    Wang et al.~\cite{wang2023vital}
      & AWR1843, 3~Tx/4~Rx, Kinect V2
      & $14/57$ & Sports watch & Respiratory and heart rates \\
    Jiang et al.~\cite{jiang2024vision}
      & 64~GHz SFCW, 4~GHz BW, 20~Tx/20~Rx, Azure Kinect DK
      & $5.7/5.7$ & Respiratory belt and pulse oximeter & Respiratory and heart rates \\
    \midrule
    \multicolumn{5}{@{}l}{\textit{Mechanical validation platform}} \\
    Yi et al.~\cite{Yi2026ThoracoabdominalSimulator}
      & N/A
      & N/A\tnote{c} & SCG sensor & Replayed thoracoabdominal vibrations \\
    \bottomrule
  \end{tabularx}
  \begin{tablenotes}[flushleft]
    \footnotesize
    \item[a] BW denotes waveform bandwidth.
    \item[b] Range resolution is given in centimeters. Paired values give nominal azimuth/elevation resolutions in degrees. For Xia et al.~\cite{xia2023metabreath}, $13^\circ$ was the minimum angular separation tested between subjects. Where board specifications are unavailable, the broadside estimate is $\Delta\theta\approx\lambda/D$ radians, where $\lambda$ is the wavelength and $D$ the effective aperture along the relevant axis. For $N$ virtual elements at half-wavelength spacing, this is approximately $2/N$ radians.
    \item[c] NS indicates that the reviewed material did not specify the resolution or reference device. N/A denotes a field that does not apply to the platform.
  \end{tablenotes}
  \end{threeparttable}
\end{table*}

\subsection{Spatial Discrimination and Anatomical Site Localization}
\label{sec:hw_spatial_localization}

The two steps of spatial sensing described in Section~\ref{sec:spatial_fine_grained} have distinct hardware requirements. The radar must first distinguish echoes from different parts of the body. The system must then locate the region of physiological interest within those observations.

\subsubsection{Spatial Discrimination}

\emph{Fixed-beam SISO CW radar as a baseline.} Fig.~\ref{fig:hardware system}(a) shows the baseline configuration, a fixed-beam, SISO radar transmitting a single CW tone. Its received signal is sensitive to small displacements, but contributions from the illuminated regions are superimposed. This configuration provides neither range bins nor independent angular measurements for separating cardiac, respiratory, and other motion by location.

\emph{Wideband radar for range discrimination.} FMCW, stepped-frequency continuous-wave (SFCW), and impulse-radio ultra-wideband (IR-UWB) radars separate echoes by propagation delay, as illustrated in Fig.~\ref{fig:hardware system}(b)~\cite{bao2026motion,ren2021vital,qiao2022contactless,zhang2019bioradar,zhaoMicrowave2025,HuangMicrowave2024,ren2021multitarget}. The effective signal bandwidth determines the nominal range resolution. The sensing geometry determines how a separation along the thoracic surface projects onto the radar's range axis, as described in Section~\ref{Beamforming}. Bao et al.~\cite{bao2026motion} directed a single-channel FMCW radar obliquely toward the chest so that different range bins captured predominantly cardiac or respiratory motion. They selected the heartbeat-dominated bin by its energy variance and evaluated the resulting heart rate against a wearable ECG patch. Range discrimination and angular discrimination can be combined in the same platform, as illustrated by the FMCW and SFCW MIMO systems in Table~\ref{tab:hardware_system}.

\emph{MIMO radar arrays for angular discrimination.} Thoracic regions at similar ranges can return echoes from different directions. A MIMO radar combines transmit--receive pairs into a virtual array, as shown in Fig.~\ref{fig:hardware system}(c). Its nominal angular resolution scales as $\Delta\theta\propto\lambda/D$, where $\lambda$ is the wavelength and $D$ is the effective aperture. Operation at millimeter-wave frequencies (30--300~GHz) allows compact arrays, while the virtual aperture provides angular discrimination. Systems that also resolve range can thus separate cardiopulmonary motions across body-surface regions~\cite{li2023motion,chen2022contactless,ren2024noncontact,9439202,fan2023radiofrequency}.

\emph{Programmable metasurfaces for beam steering and near-field focusing.} Programmable metasurfaces shape the wavefront by controlling phase across the aperture~\cite{li2025contactless,chen2016review,hu2021review}. A 1-bit reflective reconfigurable intelligent surface (RIS) uses PIN diodes to switch each cell between two reflection phases about $180^\circ$ apart. For far-field steering, reflections add in phase along a selected direction, as Ma et al.~\cite{ma2019smart} demonstrated with a 2-bit array. Near-field focusing compensates for path-length differences from the cells to a point at a specified range and angle. Externally illuminated reflectors must also account for the incident phase at each cell~\cite{he2019tunable,li2018metasurfaces}.

MetaPhys~\cite{li2023metaphys} combined azimuth and elevation scans of a 1-bit RIS with FMCW range bins for three-dimensional localization and cardiopulmonary monitoring. Qiu et al.~\cite{qiu2024vision} used an observer's gaze to steer the beam of a radiating metasurface with an RF feed network. With space--time coding, MetaBreath~\cite{xia2023metabreath} used harmonic sidebands as virtual receive channels with distinct angular sensitivities and separated subjects' respiratory signals by independent component analysis. Li et al.~\cite{li2024multiperson} focused different harmonics at distinct near-field positions and separated the subjects' echoes by frequency.

BioMeta~\cite{li2025biometa} focused on the chest to suppress interference from moving limbs and estimated breathing rate with a mean error of 0.5~breaths/min. Resolving adjacent sites on one chest, as illustrated schematically in Fig.~\ref{fig:hardware system}(d), requires finer spatial discrimination.

\subsubsection{Anatomical Site Localization with Vision Guidance}

Once the radar can distinguish candidate regions, a camera can guide the choice of measurement site, as shown in Fig.~\ref{fig:hardware system}(e). Camera--radar calibration maps a visual landmark or target region into radar coordinates. The resulting position can restrict the search for a suitable radar measurement point or directly guide beamforming.

Shokouhmand et al.~\cite{9767844} combined a red, green, and blue (RGB) camera with depth sensing (RGB-D) and an FMCW radar. They interpolated a torso reference point from pose landmarks and mapped it into radar coordinates using the offsets between the sensors. The camera supplied the elevation and narrowed the search to 48 candidate range--azimuth pairs on a Capon map. Receive beamforming and singular-value-based point selection then identified a monitoring point for respiration and heartbeat extraction.

In their vision-assisted radar vital sign monitor (VaR-VSM), Wang et al.~\cite{wang2023vital} used the You Only Look Once (YOLO) detector in RGB images and changes in bounding-box position and width to identify subjects at fixed locations. Each bounding box defined an angular interval on the radar range--angle map. A peak search within that interval estimated the target's range and angle for transmit and receive beamforming. For crowded scenes, Jiang et al.~\cite{jiang2024vision} combined an Azure Kinect DK depth camera with a 400-element virtual SFCW MIMO array. They used a corner reflector and an affine transformation to register the sensors with centimeter-level accuracy. MediaPipe torso landmarks and the depth point cloud then supplied each subject's chest center for coherent radar beamforming.

\subsection{Integration of Reference Modalities}
\label{sec:hw_reference_modalities}

Synchronized reference sensors serve two purposes. ECG supplies electrical landmarks for aligning RCG features within the cardiac cycle and a waveform reference for evaluating ECG-like waveform generation, as discussed in Section~\ref{sec:physiological-interpretation}. SCG records local chest-wall vibrations and thus provides a mechanical reference for assessing the radar-derived motion waveform at the corresponding site~\cite{ren2024noncontact,hu2026multi}.

Ren et al.~\cite{ren2024noncontact,ren2026synchronized} describe the sensing framework and wireless implementation of MultiVital, a system for validating radar measurements of cardiac motion at five auscultation sites.
To align the measurements in space, the framework uses the aortic site as a reference for the cascaded mmWave MIMO array and locates the pulmonary, mitral, tricuspid, and Erb's sites by their azimuth and elevation relative to the radar. This registration pairs each radar waveform with the SCG recording from the same site.
To align the recordings in time, the wireless implementation uses a common acquisition and control system to synchronize the radar with five SCG channels and one ECG channel. Flexible printed circuits and a low-power microcontroller allow the ECG and SCG sensors to be integrated into compact wearable modules.
The synchronized ECG identifies individual cardiac cycles, enabling beat-by-beat comparison of each radar waveform with its local mechanical reference.

\subsection{Complementary Validation Systems}
\label{sec:hw_validation_systems}

In human-subject experiments, reference sensors record the motion that occurs during a particular measurement. A mechanical simulator complements these recordings by applying the same prescribed motion at known sites across repeated measurements. The choice of sites reflects the spatial distribution observed in physiological studies. Qiao et al.~\cite{qiao2022contactless} found that cardiac vibrations were most prominent in the precordial region in theoretical and multi-angle radar analyses. Zhu et al.~\cite{zhu2026multidimensional} likewise found that cardiac vibrations concentrated in the left precordial area, while the distribution of respiratory motion across the chest and abdomen varied with breathing pattern.

Yi et al.~\cite{Yi2026ThoracoabdominalSimulator} implemented a synchronized ten-point simulator with five abdominal points (P1--P5) primarily for respiration and five precordial and lateral thoracic points (P6--P10) for cardiac vibrations. Its modular micro lead-screw stages have a 40~mm stroke, $2~\mu\mathrm{m}$ precision, and a maximum frequency of 250~Hz. Wired synchronous control allows the stages to replay prerecorded waveforms with adjustable amplitudes and timing. Repeating a prescribed pattern provides a benchmark for testing whether radar can distinguish neighboring sites and recover the waveform at each site.

\section{Datasets}
\label{sec:datasets}

Holographic Bio-Radar aims to recover motion at distinct thoracic sites and relate that motion to events within each cardiac or respiratory cycle. 
Datasets provide the measurements and reference signals needed to evaluate both tasks.
Table~\ref{tab:radar_vitals_dataset_comparison} compares eight datasets along five dimensions: temporal waveform fidelity, spatial multi-point annotation, reference modalities or labels, individual and scenario diversity, and data availability.
Evaluating solutions to the electromagnetic inverse problem defined by $\mathcal G_{\rm em}$ in~\eqref{eq:phys_motion_radar_mapping_c} requires both \textit{temporal waveform fidelity}, assessed from the shape and timing of motion recovered from $\mv y(t)$, and \textit{spatial multi-point annotation}, which links each waveform $u_p(t)$ to its thoracic site $p$.
\textit{Reference modalities or labels} such as a phonocardiogram (PCG) or an impedance cardiogram (ICG) provide independent observations of physiological activity for evaluating solutions to the physiological inverse problem defined by $\mathcal G_{\rm phy}$ in~\eqref{eq:phys_motion_radar_mapping_b}.
\textit{Individual and scenario diversity} provides the basis for judging whether a method can generalize to the people and conditions it will encounter in practice.
\textit{Data availability} determines which stages of the sensing chain, including physiological mapping $\mathcal G_{\rm phy}$ and electromagnetic mapping $\mathcal G_{\rm em}$, can be reanalyzed.

\begin{table*}[htbp]
  \centering
  \begin{threeparttable}
  \caption{Radar datasets  relevant to Holographic Bio-Radar.}
  \label{tab:radar_vitals_dataset_comparison}
  \footnotesize
  \setlength{\tabcolsep}{2.5pt}
  \renewcommand{\arraystretch}{1.04}
  \begin{tabularx}{\linewidth}{@{}>{\raggedright\arraybackslash}p{0.098\linewidth}
    >{\raggedright\arraybackslash}p{0.128\linewidth}
    >{\raggedright\arraybackslash}p{0.132\linewidth}
    >{\raggedright\arraybackslash}p{0.139\linewidth}
    >{\raggedright\arraybackslash}p{0.138\linewidth}
    Y >{\raggedright\arraybackslash}p{0.145\linewidth}@{}}
    \toprule
    \textbf{Dataset} & \textbf{Radar setup}\newline (freq./BW, GHz) & \textbf{Temporal waveform fidelity}\tnote{a} &
    \textbf{Spatial multi-point annotation} & \textbf{Reference modalities or labels} &
    \textbf{Individual and scenario diversity} & \textbf{Data availability}\tnote{b} \\
    \midrule
    Shi et al.~\cite{shi2020heartsounds}
      & Six-port CW, 24
      & Heart-sound timing and shape against PCG
      & Named chest, back and carotid sites in separate trials
      & ECG, PCG and respiration traces, ECG R-peaks and T-wave ends
      & 11 subjects, 223~min across sites, postures, speech and exercise recovery
      & \href{https://doi.org/10.6084/m9.figshare.c.4633958}{Figshare}: baseband I/Q and event times \\
    \addlinespace[2pt]
    Schellenberger et al.~\cite{schellenberger2020clinical}
      & Six-port CW, 24
      & Beat timing and pulse shape against cardiovascular traces
      & One chest region per recording
      & ECG, thoracic impedance, ICG and continuous blood pressure
      & 30 healthy adults, 24~h across rest, tilt, apnea and Valsalva maneuvers
      & \href{https://doi.org/10.6084/m9.figshare.12186516}{Figshare}: baseband I/Q \\
    \addlinespace[2pt]
    Yoo et al.~\cite{yoo2021child}
      & IWR6843, FMCW, \mbox{60.25/3.75}, \mbox{1~Tx/4~Rx}
      & 20~frames/s, validated for heart rate and respiration rate
      & One child in the radar beam, no thoracic landmarks
      & ECG and impedance respiration from a clinical monitor
      & 50 children under 13, seated in a chair or car seat, with incidental movement
      & \href{https://doi.org/10.6084/m9.figshare.13515977.v1}{Figshare}: IF samples and derived vital signs \\
    \addlinespace[2pt]
    Chen et al.~\cite{chen2022contactless}
      & AWR1843, MIMO FMCW, \mbox{77/3.32}, \mbox{3~Tx/4~Rx}
      & Cardiac motion at 200~frames/s, aligned to ECG
      & 50 simultaneous motion traces with 3D radar coordinates
      & Synchronized ECG waveform
      & 35 participants, 10~h supine across two breathing patterns, exercise recovery and sleep
      & \href{https://github.com/jinbochen0823/RCG2ECG}{Author request}: 4.55~h of processed RCG, coordinates and ECG \\
    \addlinespace[2pt]
    Sadeghi et al.~\cite{sadeghi2024dataset,sadeghi2024guideline}
      & AWR1642BOOST, FMCW, 77/4, \mbox{2~Tx/4~Rx}
      & Rate validation only
      & Distance and viewing angle by trial, no thoracic landmarks
      & Polar H10 heart rate and verified breath counts
      & 10 adults, including two with asthma and one meditator, in 456 one-minute trials across views and activity states
      & \href{https://doi.org/10.4121/48acba04-96bc-4131-b52f-9e18458ad92b}{4TU}: ADC samples, range maps and chest displacement \\
    \addlinespace[2pt]
    Lei et al.~\cite{lei2024multitarget}
      & IWR6843ISK, FMCW, \mbox{$60/\{2,2.5,3\}$}, \mbox{3~Tx/4~Rx}\tnote{c}
      & 20~frames/s with a reference trace for each person
      & Range and angle of two people in nine layouts
      & Cardiac and respiratory traces from an ECG front end for each subject
      & Two subjects, 162 one-minute trials across layouts and three radar bandwidths
      & \href{https://doi.org/10.17632/684v4r8wfr.1}{Mendeley Data}: raw radar samples and reference traces \\
    \addlinespace[2pt]
    Wang et al.~\cite{wang2025mobivital}
      & SLMX4, IR-UWB, \mbox{7.29/1.4}
      & Breathing waveform shape against a chest belt at 50~Hz
      & 120 range bins without anatomical site labels
      & Respiratory belt and finger PPG, with radar-platform inertial data
      & 12 subjects with tripod (937~min), 11 with handheld radar (546~min) across days
      & \href{https://doi.org/10.5281/zenodo.15022885}{Zenodo}: resampled complex range profiles \\
    \addlinespace[2pt]
    Wu et al.~\cite{wu2026dataset}
      & Custom FMCW, \mbox{120/3}
      & Displacement in millimeters, separate bench waveform test
      & One displacement trace per recording
      & ECG, PPG and respiration traces, plus cuff pressure readings
      & 24 healthy adults, 96~min supine at rest and during an apnea protocol
      & \href{https://doi.org/10.21227/wq68-sv85}{IEEE DataPort} and \href{https://doi.org/10.34810/data2962}{CORA}: derived displacement \\
    \bottomrule
  \end{tabularx}
  \begin{tablenotes}[flushleft]
    \footnotesize
    \item[] IWR and AWR boards are from Texas Instruments. Yoo, Chen and Sadeghi report chirp start frequencies, and Wang reports the pulse center frequency.
    \item[a] ECG landmarks provide a timing reference. Checking how far the chest wall moves at a given site (e.g., the peak-to-peak displacement in millimeters) requires an independent displacement measurement at that site.
    \item[b] Links identify the repositories or access procedures reported by the authors. ADC denotes analog-to-digital converter.
    \item[c] Lei et al.\ enabled all three transmitters and four receivers during acquisition. Their azimuth processing uses Tx1 and Tx3 with all four receivers, yielding eight virtual array elements.
  \end{tablenotes}
  \end{threeparttable}
\end{table*}

\begin{itemize}
\item \emph{Temporal waveform fidelity.}
This dimension describes how accurately a radar measurement preserves the shape and timing of motion within each heartbeat or breath.
In Shi et al.~\cite{shi2020heartsounds}, the synchronized PCG allows the timing and relative prominence of the first and second heart sounds to be compared with CW radar measurements. In MobiVital~\cite{wang2025mobivital}, a chest belt provides a reference for the shape of each breath even when motion of the handheld radar distorts its profile. Wu et al.~\cite{wu2026dataset} tested displacement recovery with prescribed loudspeaker motion before examining human recordings. The heart rates and one-minute breath counts in Sadeghi et al.~\cite{sadeghi2024dataset,sadeghi2024guideline} support rate validation but leave within-cycle shape untested.

\item \emph{Spatial multi-point annotation.}
Site annotations link a radar waveform to the location on the body where it was measured. Shi et al.~\cite{shi2020heartsounds} identified the anatomical site for each trial, allowing comparison across placements taken on different beats. Chen et al.~\cite{chen2022contactless} provided 50 concurrent RCG traces with three-dimensional coordinates. These data reveal differences across the chest within one beat, although the coordinates lack anatomical labels and independent local motion references. Lei et al.~\cite{lei2024multitarget} labeled the range and angle of each person in a pair. Those positions support target separation, while correspondence to individual thoracic sites remains unknown.

\item \emph{Reference modalities or labels.}
The type of reference signal determines which physiological events can be interpreted. Shi et al.~\cite{shi2020heartsounds} paired ECG R-peaks and T-wave ends with heart sounds, linking electrical and acoustic events within a beat. Schellenberger et al.~\cite{schellenberger2020clinical} recorded ICG and continuous blood pressure, providing references for cardiac ejection and the arterial pulse during hemodynamic maneuvers. In Chen et al.~\cite{chen2022contactless}, ECG provides a target for ECG-like waveform generation. Wu et al.~\cite{wu2026dataset} provided ECG, pulse and respiratory waveforms for within-cycle analysis, alongside cuff readings for pressure comparisons.

\item \emph{Individual and scenario diversity.}
The reviewed datasets cover a range of populations and recording conditions.
The pediatric recordings of Yoo et al.~\cite{yoo2021child} allow evaluation on unseen children, including during incidental movement. Sadeghi et al.~\cite{sadeghi2024guideline} varied viewing angle and included two participants with asthma, giving greater scope to test sensitivity to viewing geometry than to estimate performance in asthma. MobiVital~\cite{wang2025mobivital} supports comparisons across days and between tripod and handheld recordings. Lei et al.~\cite{lei2024multitarget} recorded the same two people in nine layouts, allowing the effect of target geometry to be examined for a fixed pair.

\item \emph{Data availability.}
The stage at which data are released determines whether researchers can revisit motion recovery or must begin physiological analysis with an existing motion estimate.
With radar measurements $\mv y(t)$, such as CW I/Q samples~\cite{shi2020heartsounds,schellenberger2020clinical} or FMCW receiver samples~\cite{yoo2021child,sadeghi2024dataset,lei2024multitarget}, researchers can re-estimate thoracic motion $\mv u(t)$ and evaluate downstream physiological estimates $\mv z(t)$ against the available references. MobiVital releases complex range profiles, preserving the choice of range bin and phase-demodulation method~\cite{wang2025mobivital}. The RCGs of Chen et al.~\cite{chen2022contactless} and the displacement traces of Wu et al.~\cite{wu2026dataset} support physiological interpretation from estimated motion, with the radar-to-motion processing fixed. Chen et al.\ make 4.55~h of their 10~h collection available by institutional agreement.
\end{itemize}

In summary, high-quality public datasets provide a common benchmark for algorithm reproduction, performance validation, and fair comparison. 
However, current datasets still fall short of the requirements of Holographic Bio-Radar. 
Specifically, public datasets with synchronously acquired multi-point thoracic vibration signals remain limited, which restricts the evaluation of spatially resolved cardiopulmonary-motion analysis. 
In addition, most available datasets are collected
from healthy subjects in controlled environments, and clinical datasets covering diverse populations, pathological conditions, and real-world scenarios are still lacking. 
Finally, as the research focus shifts toward Holographic Bio-Radar and event-level physiological interpretation, future datasets would benefit from more detailed event-level annotations, standardized
evaluation protocols. 
Future efforts in dataset construction along these directions would provide stronger support for reliable
benchmarking and fine-grained physiological interpretation.

\begin{table*}[!t]
  \centering
  \begin{threeparttable}
    \caption{Physiological parameters and potential clinical applications relevant to Holographic Bio-Radar.}
    \label{tab:clincal_application}
    \small
    \setlength{\tabcolsep}{4pt}
    \renewcommand{\arraystretch}{1.18}

    \begin{tabular}{
      @{}
      >{\centering\arraybackslash}m{0.075\textwidth}
      >{\raggedright\arraybackslash}m{0.445\textwidth}
      >{\raggedright\arraybackslash}m{\dimexpr0.48\textwidth-4\tabcolsep\relax}
      @{}
    }
      \toprule
      \textbf{Organ} & \textbf{Metrics} & \textbf{Applications} \\
      \midrule

      \multirow[c]{5}{*}{Heart}
      & HR
      & Basic cardiac monitoring \cite{paterniani2023radar,10834566}
        \newline Tachycardia/bradycardia screening \cite{10695422,wang2023ecg} \\

      & R--R interval (RRI)
      & Sinus arrhythmia, AF \cite{lee2018novel} \\

      & Interval between successive ECG P waves (PPI)
      & Sinus arrhythmia diagnosis \cite{wang2023ecg} \\

      & Heart rate variability (HRV) and derived measures: low-frequency (LF) power, high-frequency (HF) power, and LF/HF ratio
      & Autonomic nervous system assessment (such as diabetes or
        myocardial infarction \cite{matsui2013development})
        \newline Sleep stage classification \cite{kwon2021attention}
        \newline Stress monitoring \cite{lee2024feasibility} \\

      & Systolic time intervals, e.g., pre-ejection period (PEP) and left ventricular ejection time (LVET)
      & Left ventricular mechanical function assessment
        \cite{9741855,lewis1977critical}
        \newline Heart failure monitoring \cite{cheng2008usefulness} \\

      \midrule

      \multirow[c]{5}{*}{Lung}
      & RR
      & Basic respiration monitoring \cite{nicolo2020importance} \\

      & Respiratory amplitude
      & Motion-adaptive cancer radiotherapy \cite{gu2012accurate} \\

      & Apnea--hypopnea index (AHI)
      & Sleep-disordered breathing monitoring \cite{zhuang2025advancing} \\

      & Morphological characteristics of respiratory waveforms
        (e.g., Envelope, End-Expiratory Baseline Rise)
      & Cheyne-Stokes respiration detection \cite{wen2024enhancing}
        \newline Sleep stage classification \cite{lei2026bioradar} \\

      & Forced expiratory volume in one second (FEV1) and forced vital capacity (FVC)
      & COPD assessment \cite{wang2023millimetre} \\

      \midrule

      \multirow[c]{3}{*}{Others}
      & TAA (e.g., thoracoabdominal phase angle,
        opposite thoracoabdominal movement time ratio)
      & COPD assessment \cite{yang2025noncontact,cano2017comparison} \\

      & Body motion
      & NDI risk screening in preterm infants \cite{kim2025autonomous} \\

      & Eye movement information (e.g., gaze point, eye saccades)
        and Blink kinematics (e.g., incomplete blink frequency,
        eye closure velocity)
      & Sleep stage classification \cite{lei2026bioradar}
        \newline Intent Recognition \cite{10314454}
        \newline Driver fatigue detection \cite{shu2022improved,Zhu2023mmdrive}
        \newline Dry eye disease severity grading, tear film break-up time prediction
        \cite{xue2025home} \\

      \bottomrule
    \end{tabular}

    \begin{tablenotes}[flushleft]
      \footnotesize
      \item[] Metrics: quantifiable physiological parameters or features
      extracted from the corresponding organ. Applications: potential
      clinical uses of these metrics, including screening, monitoring,
      assessment, and prediction. Screening refers to preliminary
      identification and does not constitute a definitive diagnosis.
    \end{tablenotes}
  \end{threeparttable}
\end{table*}

\section{Applications and Outlook}
\label{sec:applications}
Holographic Bio-Radar provides site-specific motion and within-cycle waveform information for cardiopulmonary function assessment, abnormal-event screening, and long-term monitoring. 
However, practical applications still face fundamental challenges, including an incomplete understanding of physiological mapping mechanisms, limited robustness of site-specific waveform recovery, dataset scarcity, and limited pathological interpretability coupled with insufficient clinical validation. 
This section first reviews representative clinical applications of bio-radar in monitoring and assessing the functions of the heart, lungs, and other organs, then analyzes the key challenges limiting its clinical translation and discusses future directions.

\subsection{Applications}
\label{sec:clinical_applications}
This subsection reviews representative applications of Holographic Bio-Radar for organ function monitoring and assessment. 
Table~\ref{tab:clincal_application} links physiological measurements to clinical applications. Supplementary Fig.~S1 illustrates additional use cases across the five settings shown in Fig.~\ref{fig:holographic_bio_radar}.
We focus on four case studies: chronic obstructive pulmonary disease (COPD) assessment, atrial fibrillation (AF) monitoring, and two applications involving joint physiological and motor assessment, namely neurodevelopmental impairment (NDI) risk screening in preterm infants and dry eye disease (DED) severity grading, as extensions. 
These cases highlight the ability of Holographic Bio-Radar to capture thoracoabdominal motion and subtle cardiac dynamics, and to support joint physiological and motor assessment.

\subsubsection{Respiratory Dysfunction Assessment}
COPD is a major chronic respiratory disease and a leading contributor to respiratory disease-related mortality worldwide. 
Patients with COPD may exhibit thoracoabdominal asynchrony (TAA), which can be assessed by separate contactless measurements of chest and abdominal motion with Holographic Bio-Radar.
Yang et al.\cite{yang2025noncontact} used two synchronized 120 GHz FMCW radars with narrow-beam antennas to separately measure thoracic and abdominal motion.
The thoracoabdominal phase angle was then estimated through cross-correlation between the chest and abdominal respiratory waveforms, enabling quantitative assessment of TAA.
Using chest and abdominal respiratory belts as references, they evaluated the system in 35 healthy participants, two patients with COPD, and one patient with heart failure, obtaining a mean absolute phase-angle error of 3.4°.
Moreover, abnormal thoracoabdominal phase differences were captured in both COPD patients, demonstrating its potential for contactless assessment of TAA and prolonged respiratory-pattern monitoring.

\subsubsection{Abnormal Cardiac Event Screening}
AF is a common arrhythmia characterized by an irregular heart rhythm and associated with an increased risk of stroke, heart failure, and death\cite{zoni2014epidemiology,nattel2002new}.
Since the rhythm irregularity caused by AF produces pronounced beat-to-beat variations in cardiac mechanical waveforms, radar can continuously capture such waveforms and estimate beat-to-beat intervals without direct body contact, offering potential for unobtrusive long-term AF monitoring and preliminary screening.
Yuan et al.\cite{yuan2025atrial} developed a contactless AF monitoring system using radar and artificial intelligence. 
The processing pipeline applied 3D beamforming, respiratory-interference suppression, and spatial correlation-based voxel selection to extract multi-channel cardiac-motion signals, providing spatially selective and temporally continuous measurements rather than a single global motion signal.
A teacher-student neural network was subsequently deployed, where the teacher model learned ECG-based AF diagnostic knowledge from a large-scale ECG dataset with expert annotations and guided the student model to identify AF-related features from multi-channel cardiac-motion signals.
The system was evaluated in a large-scale outpatient visitors of 6,258 individuals, including 229 patients with AF, demonstrating promising performance for contactless AF detection.
Further overnight monitoring experiments demonstrated its potential for monitoring AF in daily life.

\subsubsection{Joint Assessment of Physiological Information and Motor Behavior}
Radar can capture not only physiological signals but also movement kinematics that provide information about physiological and pathological states, enabling joint assessment of motor behavior and physiological information. 
Two applications illustrate this paradigm.
Early identification of neurodevelopmental impairment in preterm infants can guide timely intervention~\cite{chung2020neurodevelopmental}. Prechtl's General Movements Assessment relies on trained clinicians to identify abnormal movement patterns, limiting its use for continuous monitoring~\cite{prechtl1997early,valentin2005effectiveness}.
Kim et al. \cite{kim2025autonomous} used mmWave FMCW MIMO radar to identify asymmetric movements and detect cramped-synchronized general movements, then combined their frequencies into a neuroriskability (NRA) score.
Higher NRA scores were associated with poorer neurodevelopmental outcomes at follow-up, suggesting potential for contactless NDI risk screening.
The system was evaluated in both nursery and outpatient settings.

DED is associated with tear film instability and altered blink kinematics, including changes in blink completeness, eyelid closing velocity, and blink rate \cite{phadatare2015comprehensive,buckley2018assessment,wang2025blink,mitchell2021video,oganov2023dry}.
Tear film break-up time (TBUT) is a clinical indicator of tear film stability \cite{abelson2002alternative}.
Xue et al. \cite{xue2025home} proposed Blinic, which captures blink kinematics using MIMO radar and uses clinical records to guide model training through knowledge distillation.
In a cohort spanning healthy controls and patients with mild or severe DED, Blinic estimated TBUT and graded disease severity, extending the binary classification offered by SDE~\cite{xue2024sde} and DEDector~\cite{ganatra2024dedector}.
Both studies link radar-derived movement features to clinical assessments, using developmental outcomes for neonatal screening and tear film stability for dry eye grading.

\subsection{Challenges}
\label{sec:application_challenges}
The transition of Holographic Bio-Radar from laboratory validation to clinical application faces four challenges concerning physiological mapping mechanisms, robust site-specific waveform recovery, dataset scarcity, and pathological interpretability and clinical validation.
Section~\ref{sec:application_outlook} presents corresponding research directions.
\subsubsection{Limited Understanding of Physiological Mapping Mechanisms}
\label{sec:Limited Understanding}
The mapping relationship between the multi-point chest-wall motion waveforms obtained by Holographic Bio-Radar and specific mechanical events, i.e., $\mathcal G_{\rm phy}$ in equation \eqref{eq:phys_motion_radar_mapping} and its inverse process, remains unclear.
Taking simultaneous observations at multiple auscultation sites as an example, the time-series rhythmic vibration signal at each site is a combined effects of cardiac mechanical events after tissue propagation. 
How to identify specific mechanical events from these multi-point thoracic vibration signals and disentangle the effects of cardiac mechanical motion and tissue transmission on the observed features remain a challenge in achieving interpretable, fine-grained cardiac monitoring.
\subsubsection{Limited Robustness and Fidelity of Site-Specific Waveform Recovery}
\label{sec:processing_challenge}
A central processing challenge is to continuously recover motion waveforms from the same anatomical sites while preserving their amplitudes, morphology, and event timing in the presence of posture changes, respiratory interference, and RBM.
This task corresponds to recovering thoracic motion $\mv u(t)$ from radar measurements $\mv y(t)$ through the inverse of the electromagnetic mapping $\mathcal G_{\rm em}$ in~\eqref{eq:phys_motion_radar_mapping_c}.
For the techniques reviewed in Section~\ref{sec:technical}, spatial mixing and motion across range--angle cells complicate anatomical site tracking.
Respiratory harmonics and nonstationary body motion can overlap with weak cardiac signals, while phase estimation errors and interference suppression may distort recovered waveforms.
\subsubsection{Scarcity of High-Quality Public Multi-Point Multimodal Thoracic Datasets}
\label{sec:Scarcity}
Most available datasets are collected from healthy subjects in controlled environments, and clinical datasets covering diverse populations, pathological conditions, and
real-world scenarios are still lacking. 
This scarcity affects the development of algorithms. 
On the training side, the limited volume and diversity of existing data prevent data-driven models from adequately learning the complex interference patterns and waveform variations encountered in practical sensing, and may lead to overfitting. 
On the validation side, the absence of representative real-world and pathological data makes it difficult to assess whether a model can generalize across subjects, pathological conditions, and environmental conditions.
Meanwhile, the scarcity of synchronously acquired multi-point multimodal data further hinders models from exploiting spatial and cross-modal complementarity, which is important for suppressing interference and preserving physiologically meaningful waveform details.
Therefore, how to obtain high-quality, synchronously acquired multi-point multimodal thoracic vibration signals remains an open problem for long-term monitoring and clinical applications.
\subsubsection{Pathological Interpretability and Clinical Validation in Physiological Interpretation}
\label{sec:Physiological Interpretation}
A key step toward clinical translation of Holographic Bio-Radar is to map thoracic mechanical vibrations to clinically accepted signals, such as ECG, so that sensing outputs can be interpreted using existing clinical diagnostic workflows.
However, achieving such a mapping in a physiologically meaningful and pathologically interpretable manner remains challenging. 
Most existing approaches, such as ECG-like waveform generation methods, focus primarily on waveform fitting, lacking mechanistic constraints on how pathological electrophysiological changes manifest in mechanical vibrations and how such pathological information is reliably preserved in the generated ECG-like waveforms, making it difficult to guarantee pathological interpretability. 
Moreover, whether generated ECG-like waveforms can support clinical cardiac monitoring lacks systematic and standardized validation. 
\subsection{Outlook}
\label{sec:application_outlook}
The following research directions address the four challenges above by advancing physiological modeling, robust signal processing, data development, and clinical validation.
\subsubsection{Physiological Mapping Mechanism and Inference of Mechanical Events}
\label{sec:Physiological Mapping}
To establish the correspondence between the mechanical motion of individual cardiac chambers and multi-point time-series vibration signals on the chest wall, two levels of problems need to be addressed.  
On the forward level, it is necessary to clarify the spatiotemporal distribution of mechanical movements across the cardiac chambers and valves, as well as how these movements are transmitted through the chest-wall tissues to the body surface, forming multi-point vibration observations.
On the inverse level, the time-series vibrations at each chest-wall point are essentially a spatiotemporal mixture of multiple intracardiac mechanical sources after filtering by their respective transfer channels. 
Therefore, it is necessary to infer the spatiotemporal characteristics of intracardiac mechanical sources from multi-point body-surface observations, so as to identify specific chamber events and disentangle the effects of mechanical motion and tissue transmission. 
These problems can be addressed from the following three aspects. 
First, an individual-specific coupled cardiac mechanical–electrical–fluid multiphysics model can be developed to generate the spatiotemporal ``ground truth” of chamber-wall motion and valvular events \cite{xu2025cardiac}.
Second, a tissue transfer model from intracardiac mechanical sources to multi-point chest-wall vibrations should be established to disentangle mechanical motion from transmission effects. 
On this basis, the identification of chamber-specific events from multi-point time-series rhythmic vibration signals can be formulated as an inverse problem, where overdetermined conditions provided by multiple measurement points and regularization strategies are leveraged to reconstruct the spatiotemporal source characteristics of mechanical events in each chamber. 
Ultimately, such a roadmap will enable Holographic Bio-Radar to not only provide high-dimensional vibration data but also infer interpretable chamber-level mechanical events from the data. 

\subsubsection{Joint Anatomical Site Tracking and High-Fidelity Waveform Recovery}
\label{sec:processing_outlook}
Future processing frameworks should jointly track anatomical sensing sites and recover their physiological waveforms as posture and body motion change.
First, anatomical site localization and site selection can be coupled with temporal tracking to update range--angle associations and maintain signal continuity as the target moves.
Second, motion compensation and respiration--heartbeat separation should use differences in respiratory and cardiac signal strength and correlations of body motion across anatomical sites, while preserving local waveform amplitudes, relative timing, and morphology.
The electromagnetic model in~\eqref{eq:phys_motion_radar_mapping_c} can predict echoes from the estimated respiratory, cardiac, and body motions, accounting for changes in viewing geometry and the sampled anatomical region.
Recovery can then be constrained by agreement between these predicted echoes and radar measurements within noise and modeling uncertainty.
Third, evaluation should use site-matched motion references to quantify displacement error, waveform similarity, and event-timing error across posture and motion conditions.
These criteria can guide the development of processing methods that retain the spatial and temporal information required for subsequent physiological interpretation.

\subsubsection{Physics-Based Simulation and Label-Efficient Learning}
\label{sec:Simulation}
Data scarcity can be addressed along two complementary lines: generating synthetic data and reducing reliance on manual annotations. 
First, physics-based simulation, particularly the integration of vision sensor measured physiological motion displacement with electromagnetic scattering computation, offers a promising route to generating spatially resolved radar echo data, thereby addressing the lack of multi-point synchronous thoracic vibration datasets \cite{sumi2025simulation}.
Vision sensors can reconstruct subject-specific chest-wall geometry and motion, which can then be discretized into a surface mesh and used as input for computational electromagnetics (e.g., the finite-difference time-domain (FDTD) method \cite{dogaru2007computer}, physical optics approximation, or scattering-center models) to compute radar echoes.
Crucially, because the underlying physiological motion is synthetically generated, this paradigm offers the potential to simultaneously produce event-level ground truth. 
Second, self-supervised and semi-supervised learning frameworks can leverage large volumes of unlabeled radar recordings to learn transferable physiological representations. 
Pretext tasks such as contrastive learning \cite{wang2026radar}, masked reconstruction \cite{liu2026mmjepa}, and cross-modal alignment can pretrain encoders without labels. 
Semi-supervised pseudo-labeling \cite{ul2026sensing}, and transfer learning \cite{zhang2025high} can then incorporate a small amount of clinical data for fine-tuning. 
This reduces dependence on costly clinical annotations and may improve robustness across diverse populations and real-world conditions.
\begin{figure}[!t]
\definecolor{questionblue}{HTML}{799FB9}
\definecolor{questionrule}{HTML}{637E90}
\noindent\begin{tikzpicture}[inner sep=0pt,outer sep=0pt]
  \node[anchor=north west,fill=questionblue,fill opacity=.24,text opacity=1,text=black] (heading) at (0,0) {%
    \makebox[\dimexpr\columnwidth-.45pt\relax][l]{%
      \refstepcounter{questionbox}\label{box:outstanding_questions}%
      \hspace{5pt}\rule[-3pt]{0pt}{14pt}\bfseries Box~\thequestionbox. Outstanding Questions}};
  \node[anchor=north west,fill=questionblue,fill opacity=.06,text opacity=1] (body) at (heading.south west) {%
  \begin{minipage}{\dimexpr\columnwidth-.45pt\relax}
  \par\vspace{3pt}
  \noindent\hspace*{4pt}\begin{minipage}{\dimexpr\linewidth-8pt\relax}
  \small
  \begin{list}{\textbullet}{\setlength{\leftmargin}{10pt}\setlength{\labelwidth}{6pt}%
    \setlength{\labelsep}{4pt}\setlength{\topsep}{0pt}\setlength{\parsep}{0pt}\setlength{\itemsep}{3pt}}
    \item \textbf{How do cardiopulmonary mechanics and transmission through tissue shape the waveforms observed at different chest-wall sites?}
    Interpreting a local peak depends on knowing its physiological origin. Several mechanical sources contribute to each waveform, and tissue attenuates and delays their contributions differently across sites. A change in peak timing can therefore reflect either the event itself or its transmission to the surface.
    \item \textbf{How can radar signal processing track the same anatomical sites during movement while preserving local waveform shape and timing?}
    Comparisons across beats or breaths depend on observing the same tissue. A postural shift can change which region dominates an echo, and respiratory harmonics can overlap weak cardiac signals. Either effect can mimic a physiological change in waveform shape or timing.
    \item \textbf{What must a public radar dataset capture to distinguish errors in local motion recovery from errors in physiological interpretation?}
    A missed event can result from a distorted motion waveform or from misinterpreting an accurate one. Few datasets pair raw echoes with synchronized motion references at multiple anatomical sites and independent event labels. Coverage of clinical populations and everyday recording conditions is also limited.
    \item \textbf{Which radar-derived waveform changes distinguish disease from normal variation reliably enough to guide clinical follow-up?}
    An ambiguous finding can trigger unnecessary follow-up or leave disease undetected. Age, comorbidities, and disease severity can affect the same feature, so disentangling their effects is essential for clinical use.
  \end{list}
  \end{minipage}\par\vspace{4pt}
  \end{minipage}};
  \draw[draw=questionrule,draw opacity=.45,line width=.45pt] (heading.north west) rectangle (body.south east);
\end{tikzpicture}
\end{figure}

\subsubsection{Mechanistic Constraints and Standardized Clinical Validation}
\label{sec:Mechanistic}
First, improving pathological interpretability requires incorporating mechanistic constraints into physiological interpretation and ECG-like waveform generation. 
Electrophysiological priors, such as ion channel kinetics, excitation–contraction coupling, and mechano-electric feedback, can be embedded into generative models as constraints to explicitly establish the link between pathological electrical changes and their observable manifestations in mechanical vibrations, and to ensure that pathological information is reliably preserved in the generated signals.
Second, a standardized clinical validation framework is needed to assess whether generated ECG-like waveforms can support cardiac monitoring. Such a framework should include synchronized ground truth, multi-center protocols, and pathology-stratified evaluation. 
By advancing both mechanistic interpretability and rigorous clinical validation, physiological interpretation can move from waveform fitting toward clinically trustworthy sensing.

\section{Conclusion}
\label{sec:conclusion}
This survey has reviewed Holographic Bio-Radar, tracing its progression from global vital-sign rate estimation to spatially resolved motion measurement and waveform- and event-level physiological interpretation.
The survey connects physiological and electromagnetic foundations with spatial and temporal processing techniques, hardware systems, public datasets, and representative clinical applications.
Its central perspective links the forward mapping from physiological activity through distributed thoracic motion to radar observations with the electromagnetic inverse problem of motion waveform recovery and the physiological inverse problem of event inference.
Within this framework, spatial discrimination and temporal waveform fidelity are treated as coupled requirements for observing localized motions and resolving meaningful events within cardiopulmonary cycles.

From an academic perspective, this survey provides a common basis for relating physiological sensing requirements to radar observation models and for guiding technical development, such as algorithm development, hardware design, and dataset construction.
It also highlights the need to evaluate waveform fidelity and physiological interpretability alongside conventional rate-estimation accuracy.
From an application perspective, the reviewed studies illustrate how site-specific motion and within-cycle waveform features may support contactless cardiopulmonary function assessment, abnormal-event screening, and long-term monitoring, with emerging extensions to infant movement and blink analysis.
These connections can help align sensing capabilities and validation strategies with specific clinical applications.
Box~\ref{box:outstanding_questions} summarizes four open questions arising from these research directions.

\bibliographystyle{RBMEreview}
\bibliography{main}

\end{CJK}
\end{document}